\documentclass[11pt,a4paper]{article}
\usepackage[margin=25mm]{geometry}
\usepackage[T1]{fontenc}
\usepackage{lmodern}
\usepackage{amsmath,amssymb}
\usepackage{graphicx}
\usepackage{microtype}
\usepackage{placeins}
\usepackage[font=small,labelfont=bf,labelsep=period]{caption}
\usepackage{xcolor}
\definecolor{linkblue}{RGB}{22,65,114}
\usepackage[colorlinks=true,allcolors=linkblue,bookmarksnumbered=true]{hyperref}
\hypersetup{
  pdftitle={Feedback-induced bistability at an Andreev parity crossing in a quantum-dot Josephson junction},
  pdfauthor={Ruixin Zhou; Yiyan Wang; Bing Dong},
  pdfkeywords={Josephson junction, quantum dot, Andreev parity crossing, feedback bistability, branch selection}
}
\renewcommand{\topfraction}{.9}
\renewcommand{\bottomfraction}{.8}

\renewcommand{\floatpagefraction}{.72}
\title{\bfseries\fontsize{15.5}{19}\selectfont Feedback-induced bistability at an Andreev parity crossing\\
in a quantum-dot Josephson junction}
\author{Ruixin Zhou$^{1,*}$, Yiyan Wang$^1$, and Bing Dong$^1$\\[5pt]
  \small $^1$Key Laboratory of Artificial Structures and Quantum Control, Ministry of Education,\\
  \small Department of Physics and Astronomy, Shanghai Jiao Tong University, Shanghai, China\\[4pt]
  \small $^*$Corresponding author: \href{mailto:SJTU-zy-zhouruixin@sjtu.edu.cn}{\texttt{SJTU-zy-zhouruixin@sjtu.edu.cn}}}
\date{}

\begin{document}
\maketitle

\begin{abstract}
Fermion parity protects an exact crossing between even- and odd-parity Andreev ground states in a phase-biased quantum-dot Josephson junction, but the open-loop degeneracy occurs only at an isolated phase. We show that an engineered current-readout-and-actuation loop unfolds this crossing into a finite phase interval with two closed-loop current branches that are stable under a specified feedback relaxation. A two-state analysis yields a positive loop-gain condition and a straddle condition requiring the crossing current to lie between the parity-resolved current plateaus. Because the protected crossing has no intrinsic avoided-crossing width, the local zero-temperature gain threshold vanishes, although the coexistence interval itself narrows linearly with gain. Thermal mixing restores a finite threshold in the parity-relaxed map, and a local two-state model predicts the corresponding effect of a parity-breaking gap. Convergence-checked noninteracting calculations give $\alpha_c\simeq0.0384$ at $T=10^{-3}\Delta$ and an independently verified gain--temperature cusp boundary. Selected finite-$U$ finite-bath calculations show that coexistence persists at interacting points. In deterministic parity-rate dynamics, opposite phase sweeps select the two branches. A simulation of an asymmetric superconducting quantum interference device (SQUID) resolves them with normalized circulating-current contrast $|\Delta j|\simeq0.33$, which vanishes when feedback is removed. The results identify the parity crossing as the element that controls the feedback bifurcation and establish a deterministic active-latch protocol; noise-activated retention is outside the present scope.
\end{abstract}
\section{Introduction}
\label{sec:intro}

In a Josephson junction containing a quantum dot, the Andreev ground state can change fermion parity---the $0$--$\pi$, or singlet--doublet, transition---as phase, gate voltage, or coupling is varied~\cite{glazman1989resonant,rozhkov1999josephson,vandam2006supercurrent,choi2004kondo,meng2009self,bauer2007spectral,zitko2015shiba,martinrodero2011josephson}. Such transitions have been mapped by Andreev spectroscopy and even--odd transport~\cite{pillet2010andreev,delagrange2015manipulating,eichler2007evenodd,defranceschi2010hybrid}. At a phase-driven transition the two parity sectors cross exactly: the inter-parity block of the Hamiltonian vanishes, so parity-conserving perturbations cannot open an avoided-crossing gap. The zero-temperature ground-state current--phase relation (CPR) is consequently discontinuous, yet without feedback the degeneracy remains confined to one phase.

Josephson multistability has been realized through geometric, magnetic, and flux-trapping mechanisms~\cite{sickinger2012experimental,goldobin2011josephson,bakurskiy2017current,bakurskiy2018protected,golod2022demonstration,baselmans1999reversing,ryazanov2001coupling}, while anomalous junctions and superconducting diodes generally retain a single-valued CPR~\cite{buzdin2008direct,reynoso2008anomalous,yokoyama2014anomalous,dellanna2007josephson,nadeem2023superconducting,ando2020observation,baumgartner2022supercurrent,yuan2022supercurrent,davydova2022universal,konschelle2009magnetic,shukrinov2017magnetization,kulikov2026driven,szombati2016josephson}. More directly related are self-consistent current-induced fields in quantum-dot junctions~\cite{cheng2023josephson,debnath2024gate,debnath2025fieldfree}, current-controlled magnetic-impurity switching~\cite{sun2025design}, and branch selection across a parameter-space $0$--$\pi$ boundary~\cite{zhang2026branch}. Passive magnetic Josephson dynamics instead couples magnetization and supercurrent through reciprocal damping or a magnetic free energy~\cite{hoffman2012nonlinear,mazanik2026phase}, and the Rashba--Edelstein effect offers a possible microscopic route to phase-dependent spin actuation~\cite{senapati2023phase}.

Here we ask a different question: how does an exact parity crossing alter the bifurcation of an explicit current-to-spin feedback loop? The nontrivial role of parity protection is not merely to provide a steep nonlinearity. By removing the intrinsic crossing width, it eliminates the local zero-temperature gain threshold; an avoided crossing would restore a finite threshold. Closing the loop leaves the spectral crossing intact but unfolds it in solution space: over a finite interval of applied phase, $I=F(I)$ has two relaxation-stable branches connected to opposite zero-temperature parity sectors. At finite temperature these outer roots bracket an unstable middle root. This fixed-phase root topology, rather than current-induced feedback by itself, is the central result.

We first derive the positive-gain, crossing-between-plateaus, and finite-temperature slope conditions and verify the resulting branch topology and parity connection (sections~\ref{sec:model} and~\ref{sec:mechanism}). We then determine when parity kinetics allows dynamical branch selection and demonstrate phase-sweep hysteresis and a common-waveform superconducting quantum interference device (SQUID) readout (section~\ref{sec:dynamics}). Preparation-conditioned CPR nonreciprocity, the gain--temperature cusp, and parameter cuts---including selected finite-$U$ points---are presented in sections~\ref{sec:diode} and~\ref{sec:regime}.

The analysis is deterministic and adiabatic. Static electronic states are equilibrated at fixed $(\varphi,h)$; in the finite-rate model each parity sector equilibrates internally while the intersector occupation remains dynamical. The engineered feedback field is a nonequilibrium control variable, so branch stability is dynamical rather than a free-energy criterion. Noise-activated retention and stochastic switching distributions require a device-specific controller model and are not treated here.

\section{Model and feedback closure}
\label{sec:model}

\emph{Geometry and parity.}~We treat a star-geometry quantum-dot Josephson junction, in which a central correlated dot couples directly to every discrete bath level representing the two superconducting leads. The dot has Coulomb interaction $U$, a tilted Zeeman field of half-splitting scale $B$ at angle $\theta$ to the feedback axis, and an engineered feedback shift. The dot--lead tunneling is spin-conserving, with no spin--orbit term (supplementary section~\ref{app:model}). The junction Hamiltonian is
\begin{equation}
H = H_{\rm dot} + \sum\nolimits_{\ell=L,R}\big(H_{\rm lead}^{\ell} + H_{\rm hyb}^{\ell}\big) + H_{\rm fb},
\end{equation}
\begin{equation}
\begin{split}
H_{\rm dot} ={}& \varepsilon_0 \sum_\sigma n_\sigma + U n_\uparrow n_\downarrow \\
&+ B\cos\theta\,(n_\uparrow - n_\downarrow) + B\sin\theta\,\big(d^\dagger_\uparrow d_\downarrow + \text{H.c.}\big).
\end{split}
\end{equation}
Here $H_{\rm dot}$ contains the interaction and tilted Zeeman field. The lead Hamiltonians $H_{\rm lead}^{\ell}$ describe Bardeen--Cooper--Schrieffer (BCS) leads (gap $\Delta$, phase $\varphi_\ell$, half-bandwidth $D$) discretized into finite Nambu baths, while $H_{\rm hyb}^{\ell}$ is the spin-diagonal tunneling. The feedback term $H_{\rm fb}=+\Delta h\,Q$ is defined below; full details are given in supplementary section~\ref{app:model}. The reference parameter set is $U=0$, $\varepsilon_0=0$, $B=0.6\Delta$, $\Gamma_{\rm lead}=1.2\Delta$, $D=5.7\Delta$, $\alpha=0.6$, and $\theta=0$.

Two bath discretizations are used. The convergence-checked three-bath-site--one-dot--three-bath-site ($3$--$1$--$3$) Matsubara fit has a $4^7$-dimensional many-body Fock space. It supplies the static CPR, the reference $U=0$ feedback and parity-rate dynamics, the cusp boundary, and the primary SQUID readout. At $U=0$, its Bogoliubov--de Gennes (BdG) representation is exactly equivalent to the many-body finite-bath calculation. The coarser two-bath-site--one-dot--two-bath-site ($2$--$1$--$2$) quadrature table is retained for the tilted-field and noncollinear thermal scans and explicitly labeled auxiliary SQUID, circuit, or switching checks ($4^5$). Their matched-temperature consistency and remaining scope limits are quantified in supplementary section~\ref{app:bath}.

The total-parity operator $\hat\Pi = (-1)^{\hat N}$ commutes with $H$, so eigenstates carry definite parity $\langle\hat\Pi\rangle = \pm 1$; in the parity eigenbasis the inter-parity block vanishes identically,
\begin{equation}
\lVert H_{eo}\rVert_F = 0,
\end{equation}
so a phase-driven inter-parity level crossing is \emph{exact} and symmetry-protected: no parity-conserving perturbation can hybridize the two sectors and create an avoided-crossing gap. Fermion parity is the rigorous eigenstate label. For the finite-temperature thermal map, a branch label refers to its lowest-energy parity sector and zero-temperature ancestry as defined in section~\ref{sec:parity}; singlet/doublet is the $\theta=0$ spin-conserving shorthand.

\emph{Feedback closure.}~We use the current scale $I_0\equiv 2e\Delta/\hbar$ and the dimensionless junction current
\begin{equation}
I \equiv i_J \equiv \frac{I_{\rm phys}}{I_0}
= \frac{1}{\Delta}\left\langle-\frac{\partial H}{\partial\varphi_L}\right\rangle_h ,
\end{equation}
with $\varphi_L=\varphi/2$ the left-lead phase in the symmetric gauge and the derivative taken at fixed $\varphi_R$.
The supercurrent biases the dot spin levels through a dimensionless actuator field $h$ measured in units of $\Delta$,
\begin{equation}
\begin{aligned}
H_{\rm fb}&=+\Delta h\,Q=+\Delta\alpha I\,Q,\qquad h=\alpha I,\\
Q&\equiv n_\uparrow-n_\downarrow=2S_z.
\end{aligned}
\end{equation}
The feedback-induced shifts of the spin-resolved levels are $\delta\varepsilon^{\rm fb}_{\uparrow/\downarrow}=\pm\Delta h=\pm\Delta\alpha I$; this equation does not denote the total levels in the external field. In the collinear limit their full diagonal shifts from $\varepsilon_0$ are $\pm(B\cos\theta+\Delta\alpha I)$, while a tilted field also mixes the spin states through its transverse component (supplementary section~\ref{app:model}).

Here $\alpha$ is the dimensionless transfer gain of a phenomenological engineered controller: a supercurrent readout drives the effective Zeeman actuator $h$. The controller input may be an analog feedback signal and need not constitute a digitized state measurement. The SQUID protocol of section~\ref{sec:dynamics} instead provides an independent flux-channel observable under the same branch-preserving waveform. The controller dynamics lies outside the electronic subsystem; only its actuator field enters the electronic Hamiltonian. Its causal response, damping, and noise are not derived microscopically.

At the frozen-field level, the current-dependent spin shift has the same form as in Ref.~\cite{cheng2023josephson}; here it is interpreted as an explicit active feedback closure whose full fixed-point set is resolved near an exact parity crossing. A passive current-induced Edelstein response could provide a related microscopic coupling, but is not assumed in the present closure. The feedback field acts \emph{in addition to} the external Zeeman field $B$, not instead of it. The self-consistent condition is $I=F(I)$, with $F(I)$ the dimensionless current evaluated at the actuator-biased levels.

\emph{Three self-consistency maps.}~We distinguish three maps. (i) The fixed-parity maps $F_{0,e/o}(I)$ are evaluated at zero $T$. (ii) The ground-state-selected map $F_{0,\rm gs}(I)$ equals $F_{0,e}(I)$ when $\mathcal F_e<\mathcal F_o$ and $F_{0,o}(I)$ when $\mathcal F_o<\mathcal F_e$, where $\mathcal F_e$ and $\mathcal F_o$ are the sector electronic free energies. It is set-valued at equality and therefore generically \emph{discontinuous} at the crossing. (iii) The parity-relaxed thermal map $F_{T,\rm rel}(I)=\sum_n w_n(T)i_n$ uses Boltzmann weights $w_n$ to smooth that discontinuity into a steep but continuous map. The turning points of the resulting fixed-point branches are \emph{saddle-node} folds at finite $T$. The zero-$T$ set-valued picture and the finite-$T$ saddle-node picture are two descriptions of the same coexistence.

\emph{Thermodynamic hierarchy.}~Four levels are kept distinct throughout. (1) At each fixed $(\varphi,h)$ the electronic degrees of freedom are equilibrated \emph{within each parity sector}, so sector-resolved free energies, Boltzmann weights, and entropies are well-defined. Every ``thermal'', ``ground-state-selected'', or entropy statement in this paper refers to this level. The static parity-relaxed map additionally uses equilibrium intersector Boltzmann weights, whereas the finite-rate parity model of section~\ref{sec:dynamics} treats $P_o$ as a dynamical occupation that can depart from equilibrium. (2) The feedback field $h$ is an additional \emph{nonequilibrium control variable}. (3) Because $h$ is conjugate to the dot spin while the closed variable is the current, the closed loop has \emph{no thermodynamic free energy in the current}. (4) Branch stability therefore follows from the chosen relaxation dynamics rather than free-energy minimization. The branches are obtained by integrating a minimal Markovian feedback-field relaxation whose fixed points \emph{are} the self-consistent solutions (section~\ref{sec:dynamics}).

\emph{Bath.}~The continuum BCS lead is represented by finite discrete-bath exact diagonalization (ED). The discretization methods, their convergence, and an independent open-loop Wilson-chain numerical renormalization group (NRG) benchmark are detailed in supplementary section~\ref{app:bath}.

\section{Mechanism: crossing to coexistence}
\label{sec:mechanism}

At fixed applied phase $\varphi$, a \emph{root} is a solution of $I=F(I)$; a \emph{branch} is obtained by following such a root continuously as $\varphi$ varies.

\begin{figure}[!htbp]
\centering
\includegraphics[width=\linewidth]{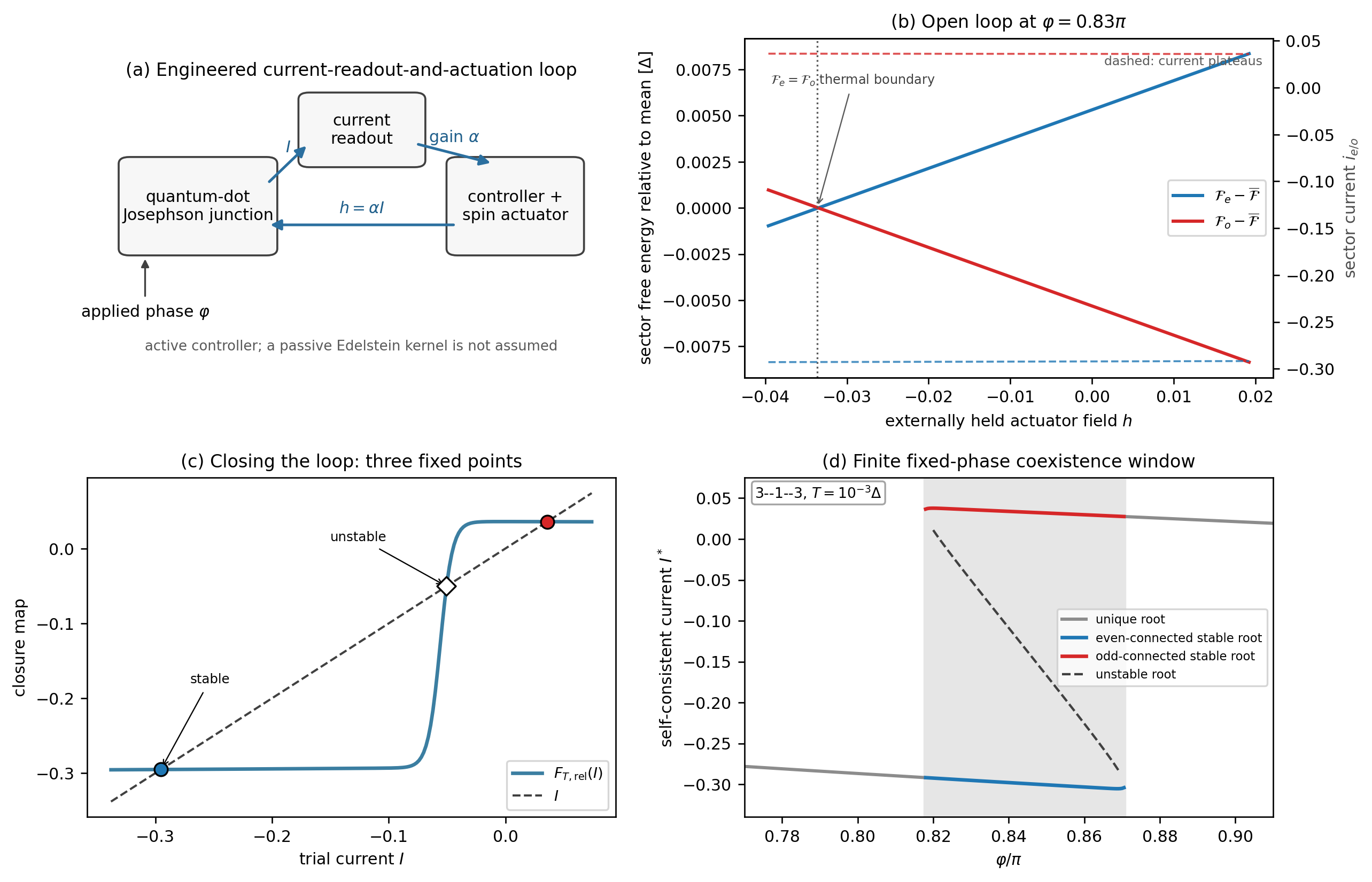}
\caption{Parity-crossing mechanism and the resulting closed-loop bistability. (a) The active current-readout-and-actuation loop: the junction current is read out and converted by a controller into the spin-dependent actuator field $h=\alpha I$. (b) Open-loop even- and odd-sector free energies relative to their mean at $\varphi=0.83\pi$ (solid) meet at the thermal parity boundary, while the sector currents form distinct plateaus (dashed, right axis). The underlying zero-temperature eigenenergy crossing is exact because fermion parity forbids intersector hybridization. (c) Closing the loop produces three intersections of $F_{T,\rm rel}(I)$ with $I$: two relaxation-stable outer roots and one unstable middle root. (d) Following these roots in phase gives a finite coexistence window; the stable branches are connected to opposite zero-temperature parity sectors. Panels (b)--(d) use the convergence-checked $3$--$1$--$3$ Matsubara bath, the reference $U=0$ parameters, and $T=10^{-3}\Delta$.}
\label{fig:cpr}
\end{figure}

\emph{Causal chain.}~In the open-loop problem, with $h$ treated as an externally held actuator field, the even- and odd-parity sector \emph{energies} cross exactly at the parity transition $h_c(\varphi)$, defined by $E_e(\varphi,h_c)=E_o(\varphi,h_c)$ at fixed $\varphi$. After closing a nonzero-gain loop, the closure $h=\alpha I$ maps this crossing to the current coordinate $I_\times(\varphi)=h_c(\varphi)/\alpha$ for $\alpha\neq0$. The fixed-parity sectors carry distinct current plateaus $i_e$ and $i_o$, so the zero-temperature ground-state-selected current jumps from one plateau to the other at the crossing; their spins are $s_e$ and $s_o$, with $s_j\equiv\langle S_z\rangle_j$. For the two-state formulas we write $\{(i_1,s_1),(i_2,s_2)\}=\{(i_e,s_e),(i_o,s_o)\}$; simultaneously interchanging labels $1\leftrightarrow2$ leaves the loop gain below unchanged. Closing the loop makes the current a self-consistent fixed point of $F(I) = I$; near the crossing $F$ acquires a steep segment, and the loop self-amplifies when the loop gain is positive,
\begin{equation}
\Xi \equiv \alpha (i_2 - i_1)(s_1 - s_2) > 0.
\end{equation}
For the steep segment to support \emph{two} coexisting plateau roots, the parity-crossing current $I_\times$ must lie between the two plateaus, the crossing-between-plateaus condition (hereafter, the straddle condition):
\begin{equation}
(I_\times - i_1)(I_\times - i_2) < 0.
\end{equation}
In the zero-$T$ plateau limit, $\Xi > 0$ with the straddle yields two pure-parity fixed points separated by a set-valued (discontinuous-envelope) boundary rather than a smooth middle root. In the parity-relaxed finite-$T$ map, thermal smoothing produces the canonical three-root structure: two relaxation-stable outer branches bracket one unstable middle root over a finite coexistence interval. This structure requires the maximum map slope to exceed unity, $\max_I F'_{T,\rm rel}(I)>1$, where $F'\equiv dF/dI$ is the slope of the closure map. Thus $\Xi > 0$ and the straddle are necessary but, at finite $T$, sufficient only together with this gain condition. $\Xi$ is intrinsic to the $I$-closure and independent of sign conventions. The two-state limit assumes a single transverse inter-parity crossing, two isolated states, and continuous plateau maps with no additional in-sector roots; outside it, $\Xi$ and the straddle do not by themselves exclude additional same-sector roots. The resulting multivalued self-consistent CPR is shown in figure~\ref{fig:cpr}.

\emph{Why the exact crossing matters.}~The protected crossing lets the local threshold set by its width vanish at low temperature. Model the switching segment as $i(h)=\bar\imath+(\Delta i/2)\tanh[(h-h_c)/w]$, with $\Delta i\equiv|i_2-i_1|$ for $i_2>i_1$ and $\Delta s\equiv|s_1-s_2|$. Self-amplification requires $\alpha\,\Delta i/(2w)>1$, hence $\alpha_c=2w/\Delta i$, while $\Xi>0$ fixes the sign. This estimate assumes nearly constant plateaus and a parity-breaking perturbation that only smooths the isolated two-level crossing; any finite width then restores a proportional threshold. Matching the central slope for an avoided gap $\delta E$ gives $w_\delta\simeq(\delta E/\Delta)/(2\Delta s)$ and $\alpha_c\simeq(\delta E/\Delta)/(\Delta i\,\Delta s)$; the reference plateaus give $\alpha_c\approx0.08$ at $\delta E=0.005\Delta$. Thermal mixing gives $w_T\approx(T/\Delta)/\Delta s$. Exact parity protection enforces $w\to0$, allowing arbitrarily weak positive gain locally at $T\to0$ whenever the straddle holds.

The vanishing local gain threshold does not imply a finite-width coexistence interval at vanishing gain. For a smooth crossing line, let $h_c(\varphi_0)=0$ and $h_c'(\varphi_0)\neq0$. In the zero-temperature plateau model the two boundaries satisfy $h_c(\varphi_{1,2})=\alpha i_{1,2}$, so, to leading order,
\begin{equation}
\Delta\varphi_{\rm coex}\equiv|\varphi_2-\varphi_1|
\simeq \frac{\alpha\,|i_2-i_1|}{|h_c'(\varphi_0)|}.
\end{equation}
The coexistence window therefore narrows linearly as $\alpha\to0$; finite operational phase and noise margins still require finite gain. Applied to the thermal width, the local model gives $\alpha_c\simeq0.033$ at $T=10^{-3}\Delta$ and $0.54$ at the cusp endpoint, against the directly solved $0.03840$ and $0.6$ (section~\ref{sec:regime}).

\subsection{Ground-sector parity, dot spin polarization, and entropy diagnostics of the coexisting branches}
\label{sec:parity}

The mechanism predicts that the two stable outer roots of the self-consistent map $I=F(I)$ descend from the two fixed-parity currents $i_e$ and $i_o$ and therefore connect to opposite-parity ground states.
At finite temperature the parity-relaxed map is a thermal mixture over both sectors, so the thermal electronic state associated with each root is not an exact parity eigenstate.
Throughout this paper, the parity label of a finite-$T$ branch denotes the lowest-energy sector at its biased self-consistent point and the fixed-parity root to which it connects as $T\to0$.
We determine this ground-sector ancestry directly.
At each $\varphi$ inside a coexistence window we solve the biased many-body problem in conserved $q=N_\uparrow-N_\downarrow$ sectors. For each self-consistent current $I^*$, we read off the ground-sector $q$, the signed singlet--doublet gap $\Delta E_{\rm SD}\equiv E_{\rm odd,\min}-E_{\rm even,\min}$, the dot spin-polarization magnitude $|\langle Q\rangle|$, and the many-body entropy $S(T)=(\langle H\rangle-\mathcal F)/T$. Here $k_B=1$ and $\mathcal F$ is the electronic free energy.
The two outer roots have different lowest-energy parity sectors throughout the window (table~\ref{tab:parity}). One is connected to an even-parity BCS/Andreev-like ground state with $q=0$ and small residual spin polarization, $|\langle Q\rangle|\approx0.1$. The other is connected to a polarized odd-parity ground state with $q=-1$ and $|\langle Q\rangle|\approx0.46$.
At the representative $U=0$, $B=0.6\Delta$ point, the odd sector is Zeeman split. We therefore use ``doublet'' only as conventional shorthand for the spinful odd-parity $\pi$-sector branch; it is neither an exactly degenerate multiplet nor an interaction-induced local moment, and no Kondo screening is implied.
The bistability is therefore not a smooth same-sector fold amplified by feedback. It is the feedback-stabilized coexistence of two thermal self-consistent roots whose lowest-energy sectors are held on opposite sides of the exact inter-parity crossing (section~\ref{sec:model}, $\lVert H_{eo}\rVert_F=0$).
Fermion parity remains the exact superselection label of the Hamiltonian eigenstates; their ground-sector ancestry supplies the low-temperature branch label, and the dot spin-polarization magnitude $|\langle Q\rangle|$ is a local branch diagnostic.

\begin{table}[!htbp]
\small
\caption{Ground-sector parity ancestry of the two coexisting roots across the window ($3$--$1$--$3$ Matsubara, reference parameter set, $T = 10^{-3}\Delta$). The lower- and higher-current roots are even-connected and odd-connected, respectively, throughout the sampled window. $\Delta E_{\rm SD} \equiv E_{\rm odd,\min} - E_{\rm even,\min}$.}
\label{tab:parity}
\centering
\begin{tabular}{ccccc}
\hline
$\varphi/\pi$ & branch & $I^*$ & $q$ & parity ($\Delta E_{\rm SD}/\Delta$) \\
\hline
0.8209 & even-connected & $-0.2926$ & $0$  & even (singlet), $+0.0549$ \\
0.8209 & odd-connected  & $+0.0376$ & $-1$ & odd (doublet), $-0.0084$ \\
0.8436 & even-connected & $-0.2989$ & $0$  & even (singlet), $+0.0324$ \\
0.8436 & odd-connected  & $+0.0331$ & $-1$ & odd (doublet), $-0.0309$ \\
0.8663 & even-connected & $-0.3049$ & $0$  & even (singlet), $+0.0097$ \\
0.8663 & odd-connected  & $+0.0284$ & $-1$ & odd (doublet), $-0.0535$ \\
\hline
\end{tabular}
\end{table}

The signed gap $\Delta E_{\rm SD}$ makes the fold geometry explicit: as $\varphi$ sweeps the window, the even-connected (singlet) branch approaches its crossing ($\Delta E_{\rm SD}$: $+0.0549 \to +0.0097$), while the odd-connected (doublet) branch moves farther from its crossing ($-0.0084 \to -0.0535$). The window is bounded by two self-consistent saddle-node folds---the odd-connected fold near the low-$\varphi$ edge and the even-connected fold near the high-$\varphi$ edge. Each lies \emph{close to, but not coincident with}, the corresponding branch's open-loop parity crossing: at the sampled near-edge points $|\Delta E_{\rm SD}| \approx 0.008$--$0.010\Delta$ (table~\ref{tab:parity}), small but nonzero. The boundary is therefore a feedback-stabilized fold rather than the bare $\Delta E_{\rm SD} = 0$ crossing line. The two coincide only in the sharp $T \to 0$ plateau limit, where each branch terminates as its fold merges with its crossing.

\begin{figure}[!htbp]
\centering
\includegraphics[width=\linewidth]{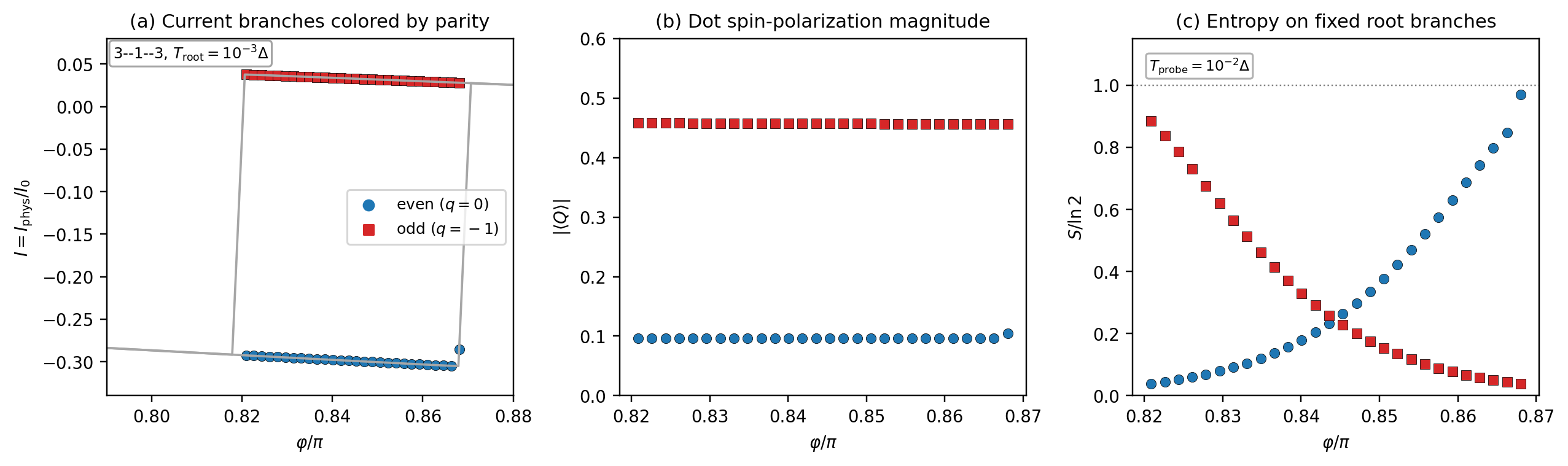}
\caption{Parity-resolved branch character and thermal near-degeneracy of the coexisting branches. (a) Self-consistent current branches identified by their lowest-energy sector: blue circles denote even ($q=0$), and red squares denote odd ($q=-1$). (b) Dot spin-polarization magnitude $|\langle Q\rangle|$, small ($\approx0.1$) on the even-connected root and large ($\approx0.46$) on the odd-connected root. (c) Spectrally reweighted many-body entropy $S/\ln 2$ ($k_B=1$), enhanced toward unity on whichever branch approaches its parity crossing near a fold edge. Gray connecting segments in (a) guide the eye along the unique-root continuation outside the coexistence window. Data are from the $3$--$1$--$3$ Matsubara finite discrete-bath ED at the reference parameters. The self-consistent branches are obtained at $T_{\rm root}=10^{-3}\Delta$; panel (c) reweights their fixed spectra at $T_{\rm probe}=10^{-2}\Delta$ and is not a same-temperature self-consistent branch evolution.}
\label{fig:threefold}
\end{figure}

\emph{Entropy signature.}~Because a physical longitudinal field ($B\cos\theta = B$ here) splits the doublet's two spin sectors, the strict $T\to0$ residual entropy vanishes on both branches. To expose the residual inter-parity near-degeneracy without recomputing the closed-loop branches at a different temperature, figure~\ref{fig:threefold}(c) spectrally reweights the fixed $T_{\rm root}=10^{-3}\Delta$ solutions at $T_{\rm probe}=10^{-2}\Delta$. The resulting entropy reaches $\approx0.88\ln 2$ on the odd-connected branch near the low-$\varphi$ fold and $\approx0.97\ln 2$ on the even-connected branch near the high-$\varphi$ fold. In each case the enhanced branch has $|\Delta E_{\rm SD}|\lesssim T_{\rm probe}$, so the two parity sectors are near-degenerate and thermally mixed.

The migration of this near-$\ln 2$ enhancement between branches is a spectral near-degeneracy diagnostic consistent with the parity-crossing origin of the folds; it is not an independent thermodynamic proof of that mechanism. Ground-sector ancestry is established independently by the sector-resolved $q$ readout, not by entropy alone. The microscopic crossing $E_e=E_o$, the self-consistent fold ($g=\partial_Ig=0$), and the entropy maximum are related but need not coincide except in the sharp $T\to0$ plateau limit. At the sampled near-edge points table~\ref{tab:parity} gives $|\Delta E_{\rm SD}|\approx0.008$--$0.010\Delta$, not zero. Warming past this scale thermally mixes the sectors and rounds the fold, consistent with $F'_{T,\rm rel}\sim\Xi/[2(T/\Delta)]$. Figure~\ref{fig:threefold} collects the parity-, moment-, and entropy-resolved branch character. The branch-resolved sector-minimum energies, the spectral-temperature reweighting of the entropy across and beyond the window, and a sweep-ordered reconstruction along the sweep sequence are collected in supplementary section~\ref{app:spectra}.

\emph{Consequence for CPR nonreciprocity.}~The odd-connected root is spin-polarized: its lowest-energy sector has $q=-1$ and $|\langle Q\rangle|\approx0.46$. A static polarization alone would \emph{not} break reciprocity---at $\alpha = 0$ the CPR is reciprocal for any $B, \theta$ (supplementary section~\ref{app:symm}); it is the \emph{combination} of the fixed longitudinal field with the current-dependent feedback that breaks the same-$\theta$ reciprocity mapping. The branch-antisymmetric component $\eta_{\rm mem}$ is therefore a preparation-conditioned CPR signature: the roots connected to even- and odd-parity ground states carry distinct, non-mirror CPRs, and $\eta_{\rm mem}$ is half the difference of their diode efficiencies. Ground-sector ancestry thus organizes the three phenomena---coexistence (roots connected to two parity sectors), memory (which feedback basin is occupied), and nonreciprocity (the distinct non-mirror CPRs of the two parity-connected branches)---under a single low-temperature branch label.

\subsection{Necessity of feedback and root-resolved identification of coexisting states}
\label{sec:alpha0}

At $\alpha = 0$ the closure map $F$ has no current dependence. Away from the isolated zero-temperature parity crossing---and throughout the finite-temperature parity-relaxed map---the equation $I=F$ therefore has a unique equilibrium-current solution. Exactly at the zero-temperature crossing, however, the degenerate parity sectors retain the set-valued ground-state envelope described in section~\ref{sec:model}. Feedback is required not to create that isolated degeneracy, but to unfold it into a \emph{finite phase interval} of multivalued solutions and two feedback-field attractors. Separately, at $\alpha = 0$ the model retains an antiunitary symmetry $\mathcal K$ that enforces a reciprocal CPR, with neither an anomalous $\varphi_0$ shift nor CPR nonreciprocity. This symmetry is verified to $10^{-13}$ in the spectrum and across the parameter survey. A finite coexistence window, and hence the branch memory or nonreciprocity built upon it, cannot arise without the $h=\alpha I$ closure (supplementary section~\ref{app:symm}).

A single-solution self-consistent iterator can return one converged value while missing other roots in a steep interval. We therefore distinguish (a) self-consistency, $F(I^*)=I^*$; (b) relaxation stability under the adopted feedback dynamics, $F'(I^*)<1$ (section~\ref{sec:dynamics}); and (c) convergence of Picard iteration, $|F'|<1$. Here $F'(I)=\alpha\,\partial_h i_J(\varphi,h)|_{h=\alpha I}$ is the closure-map slope, not the phase derivative of the CPR. A steeply negative but relaxation-stable root ($F'\ll-1$, a ``Z-root'') is self-consistent even though Picard iteration oscillates. We locate every sampled sign-change root of $g=F-I$ by re-diagonalized bisection and classify it by the directly evaluated slope $F'$. The solver taxonomy, explicit Z-root examples, and limits of the root-completeness test are given in supplementary section~\ref{app:solver}.

\section{Emergent dynamics: hysteresis and branch memory}
\label{sec:dynamics}

The coexistence of section~\ref{sec:mechanism} is a \emph{static} statement: two self-consistent solutions exist at a fixed phase.
Observable hysteresis and memory additionally require dynamics that traps the junction on a branch and switches it at a fold.
We therefore promote the feedback field to a slow dynamical variable and adopt a minimal Markovian relaxation.
This is a modeling choice, not a microscopically derived law.
By construction, its fixed points coincide with the static self-consistent solutions.
We couple this relaxation to a resistively and capacitively shunted junction (RCSJ) circuit~\cite{stewart1968current,mccumber1968effect,tinkham2004introduction}, taking a single current table $i_J(\varphi,h)$---evaluated with $h$ held as an external actuator coordinate---as the only microscopic input.
The reference $U=0$ dynamics uses an extended $3$--$1$--$3$ Matsubara-bath BdG table, which is exactly equivalent to finite-bath ED. On their common grid it agrees with an independently generated static table to $1.8\times10^{-8}$, while the parity-sector reconstruction of the relaxed current agrees to $1.3\times10^{-8}$ (supplementary section~\ref{app:bath}).
The coupled dynamics is
\begin{align}
\tau_h\dot h &= -h + \alpha\, i_J(\varphi,h) \quad\text{(feedback-field relaxation)},\\
\beta_c\ddot\varphi + \dot\varphi &= i_b - \varsigma\cdot i_J(\varphi,h),\quad \varsigma = -1 \quad\text{(RCSJ)},
\end{align}
with $\dot\varphi \propto V$. The sign $\varsigma=-1$ follows from the current-direction and phase conventions of supplementary section~\ref{app:dyn} and is cross-checked by energy monotonicity. Its operational consequence is the stationary (zero-voltage) condition $i_b=-i_J$: the applied bias and dimensionless junction current $i_J=\langle-\partial H/\partial\varphi_L\rangle_h/\Delta$ are counted with opposite orientations. The \emph{positive-bias} critical current is therefore set by the CPR \emph{minimum}, $I_c^+=\max_\varphi(-i_J)=|\min_\varphi i_J|$, while the negative-bias critical current is set by the maximum, $I_c^-=\max_\varphi i_J$. All critical currents and diode efficiencies are quoted in this applied-bias-direction convention.

\emph{$F' < 1$ as the stability condition of the assumed relaxation.}~The fixed points of the feedback dynamics are exactly the static self-consistent solutions $h^* = \alpha\, i_J(\varphi,h^*)$; their linear stability,
\begin{equation}
\frac{d}{dh}\big[-h + \alpha\, i_J\big] < 0 \;\Leftrightarrow\; \alpha\,\partial_h i_J < 1 \;\Leftrightarrow\; \partial_I F < 1,
\end{equation}
is \emph{identical} to the reduced-flow condition $F'<1$. Within this relaxation model the branch-selection criterion follows from linear stability; it is conditional on the chosen Markovian law, not an independent microscopic derivation. This is the exact stability condition of the phase-\emph{clamped} feedback subsystem. A current-biased zero-voltage state additionally requires positive Josephson phase stiffness and, at finite $\beta_c$, the full Routh--Hurwitz conditions of the coupled system (supplementary section~\ref{app:dyn}). At the representative in-window phase $\varphi=0.83\pi$, trajectories initialized at different $h(0)$ approach the stable roots $I^*=-0.29518$ and $+0.03587$; the middle root $I^*=-0.05043$ is the separatrix. The occupied branch is therefore selected by the initial condition. Direct BdG reevaluation of the two attractors gives self-consistency residuals below $5\times10^{-8}$.

\emph{Parity kinetics.}~The closed Hamiltonian conserves fermion parity exactly, whereas environmental quasiparticle exchange changes parity incoherently~\cite{wesdorp2023dynamical}. We therefore let the odd-sector weight relax according to $\tau_p\dot P_o=P_o^{\rm eq}-P_o$, with $P_o^{\rm eq}=[1+\exp((\mathcal F_o-\mathcal F_e)/T)]^{-1}$, and couple the feedback to the sector currents through $\tau_h\dot h=-h+\alpha[(1-P_o)i_e+P_o i_o]$ (supplementary section~\ref{app:dyn}). The $3$--$1$--$3$ sector free energies and currents are obtained by parity-projected BdG and reproduce explicit parity-block ED to machine precision on validation points.

\begin{figure}[!htbp]
\centering
\includegraphics[width=\linewidth]{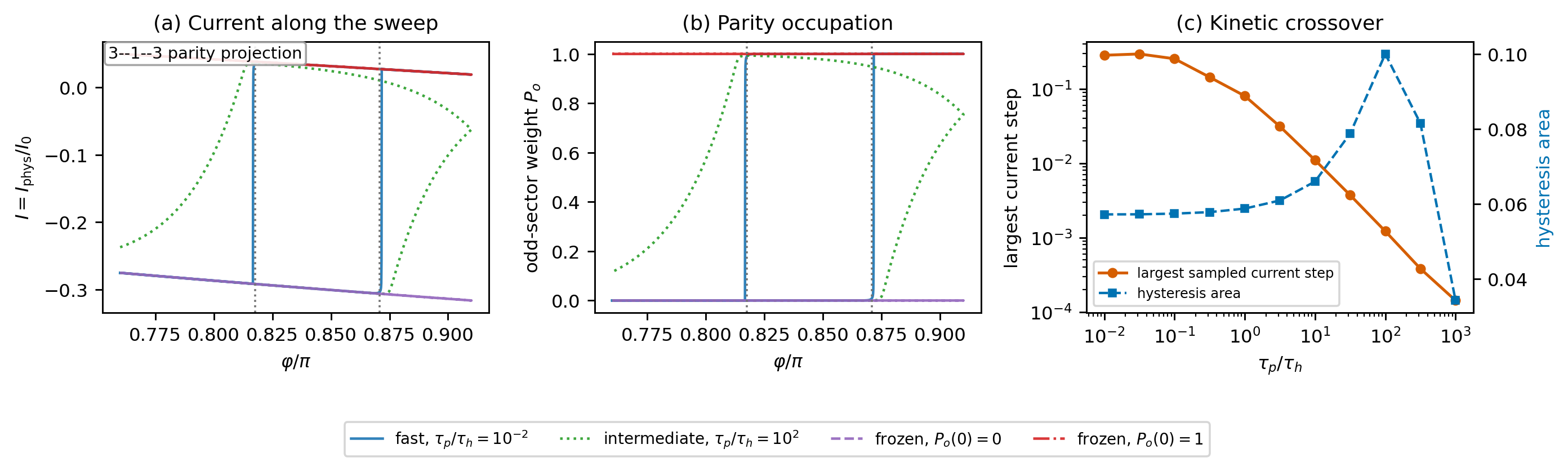}
\caption{Parity-kinetics regimes on the same $3$--$1$--$3$ sector-resolved BdG tables at $T=10^{-3}\Delta$. (a) Current along increasing- and decreasing-phase sweeps. Fast parity relaxation ($\tau_p/\tau_h=10^{-2}$; solid line) reproduces fold switching near the static folds (dotted vertical lines). Frozen-even and frozen-odd preparations remain on fixed-parity maps (dashed and dash-dotted lines), while the intermediate case ($\tau_p/\tau_h=100$; dotted curve) is rounded by occupation lag without a discontinuous jump. (b) Corresponding odd-sector occupation $P_o$. (c) Maximum step size and loop area across the rate scan; as $\tau_p$ increases toward the sweep timescale, the discontinuous fold step is rounded into a rate-lag loop. For still slower parity relaxation, the sampled loop area also decreases. Each sweep leg lasts $T_{\rm sw}=600\tau_h$.}
\label{fig:parity}
\end{figure}

Figure~\ref{fig:parity} compares the resulting regimes and a rate scan over $10^{-2}\le\tau_p/\tau_h\le10^3$ at a fixed sweep-leg duration $T_{\rm sw}=600\tau_h$. In the fast case, $\tau_p/\tau_h=10^{-2}$, the current follows the parity-relaxed map and jumps at $0.81675\pi$ and $0.87165\pi$, close to the static folds $0.81754\pi$ and $0.87086\pi$. With frozen parity, both $P_o(0)=0$ and $P_o(0)=1$ preparations ride their respective fixed-parity maps without fold switching. The intermediate example, $\tau_p/\tau_h=100$, shows a rounded rate-lag loop rather than a discontinuous jump; here $P_o$ is an ensemble-averaged occupation. Fast parity relaxation therefore does not force a unique closed-loop state: it removes the intersector lag while the slower nonlinear feedback retains two attractors. The deterministic write protocol assumes $\tau_p\ll\tau_h\ll T_{\rm sw}$; stochastic retention additionally requires $T_{\rm sw}\ll\tau_{\rm esc}$, where $\tau_{\rm esc}$ is the noise-activated interbasin escape time.

\begin{figure}[!htbp]
\centering
\includegraphics[width=0.74\linewidth]{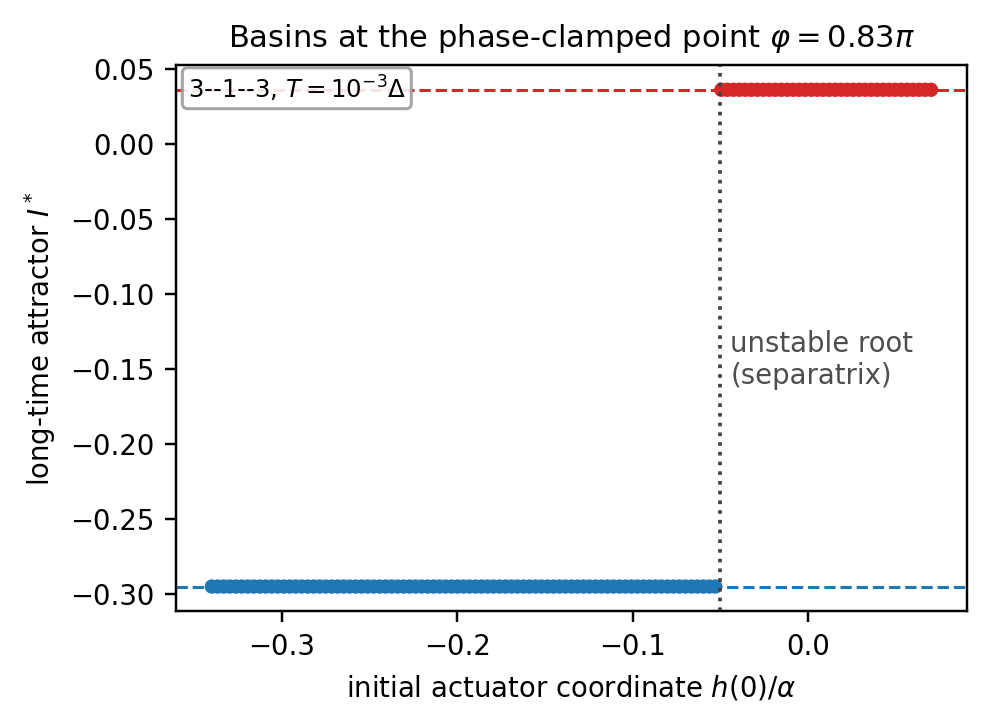}
\caption{Basins of attraction and separatrix of the phase-clamped feedback-field dynamics at $\varphi=0.83\pi$. Initial actuator coordinates $h(0)/\alpha$ flow to the stable current roots $I^*=-0.29518$ and $+0.03587$; the unstable root $I^*=-0.05043$ is the separatrix. Data: $3$--$1$--$3$ Matsubara-bath BdG, $T=10^{-3}\Delta$.}
\label{fig:basin}
\end{figure}

The corresponding phase-clamped basin and its separatrix are shown in figure~\ref{fig:basin}.

\begin{figure}[!htbp]
\centering
\includegraphics[width=0.74\linewidth]{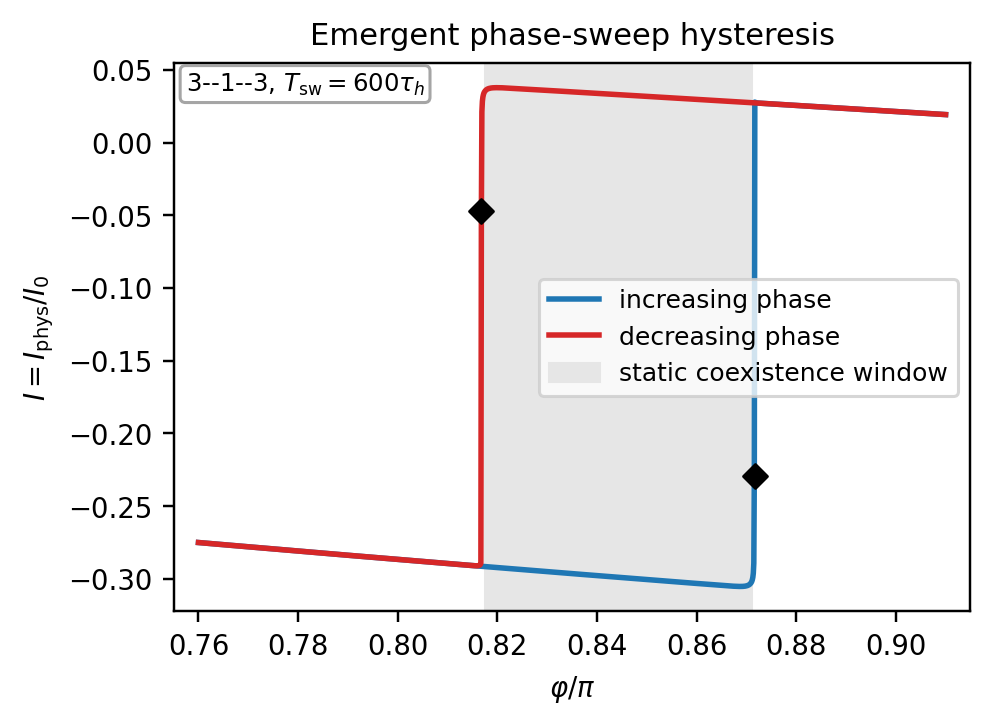}
\caption{Emergent phase-sweep hysteresis on the convergence-checked $3$--$1$--$3$ current table at $T=10^{-3}\Delta$. The increasing-phase and decreasing-phase sweeps follow complementary stable branches and jump just beyond the continuous static folds $0.81754\pi$ and $0.87086\pi$, which bound the shaded coexistence interval. The increasing-phase sweep jumps at $0.87165\pi$, whereas the decreasing-phase sweep jumps at $0.81675\pi$; black diamonds mark the finite-rate jump locations. The fold positions are solver-converged for the stated finite-bath discretization.}
\label{fig:hyst}
\end{figure}

\emph{Emergent phase-sweep hysteresis.}~Adiabatically sweeping $\varphi$ with the feedback field relaxing follows one stable branch until it disappears at a saddle-node fold. The continuous static solve gives the coexistence window $[0.81754,0.87086]\pi$. At the finite sweep rate used in figure~\ref{fig:hyst}, the decreasing-phase sweep jumps at $0.81675\pi$, whereas the increasing-phase sweep jumps at $0.87165\pi$; the small overshoot is the expected rate lag near a fold. Solver and rate checks are collected in supplementary section~\ref{app:dyn}.

\emph{Write--hold--read.}~The cycle uses two circuit protocols. Write and hold are \emph{phase-biased}: the phase is externally clamped (e.g.\ by a SQUID flux) and only the feedback field relaxes, so the RCSJ phase equation is inactive.
For the reference protocol, the two preparation states are denoted $B_1$ and $B_2$ (not to be confused with the Zeeman half-splitting $B$). State $B_1$ is the even-connected, lower-current branch at the hold phase and accesses the deeper CPR minimum. State $B_2$ is the odd-connected, higher-current branch and has the shallower accessible minimum.
An increasing-phase sweep entering from below the window writes $B_1$, whereas a decreasing-phase sweep entering from above writes $B_2$, preparing two distinct feedback states at $\varphi_0=0.83\pi$: $I=-0.29518$ and $+0.03587$, separated by $0.33105$.

With the phase held at $\varphi_0$ and the sweep drive removed, either state returns to its attractor. Over $200\,\tau_h$ the simulated current drift is below $5\times10^{-7}$; this is deterministic branch retention within the adopted controller model, not a stochastic lifetime.

\begin{figure}[!htbp]
\centering
\includegraphics[width=0.86\linewidth]{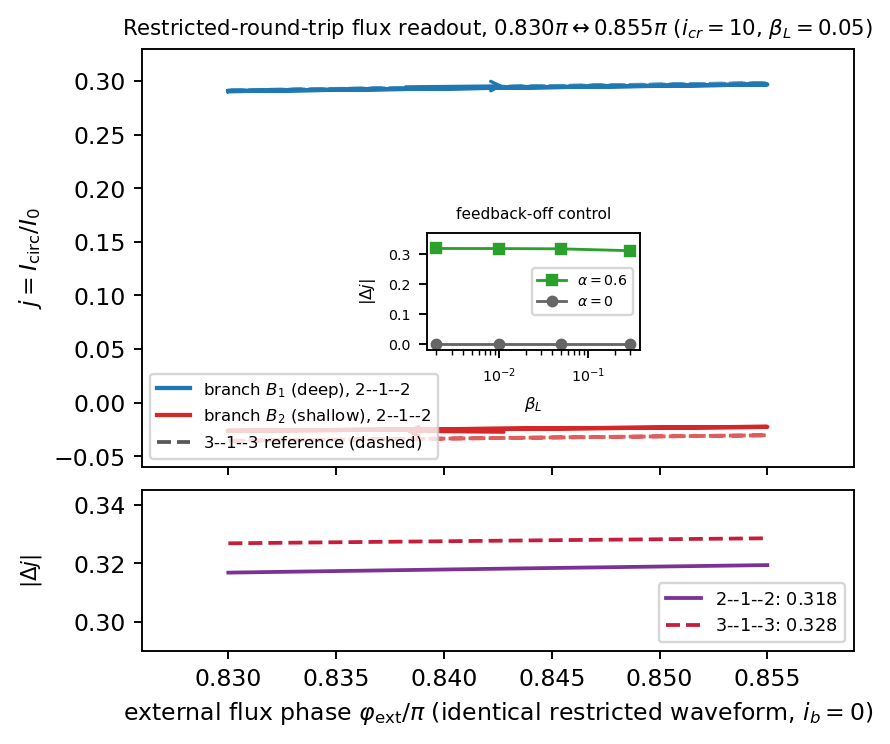}
\caption{Deterministic branch-preserving common-waveform SQUID readout using the restricted round trip $0.830\pi\leftrightarrow0.855\pi$ at bias current $i_b=0$, reference-junction critical current $i_{cr}=10$, loop-screening parameter $\beta_L=0.05$, and $T=10^{-3}\Delta$. The pair of dashed $3$--$1$--$3$ branch traces gives $|\Delta j|=0.328$ and retraces on return; the corresponding solid $2$--$1$--$2$ pair gives $0.318$. Here $B_1$ is the even-connected branch and $B_2$ the odd-connected branch. The lower panel shows the contrast, and the inset is an auxiliary $2$--$1$--$2$ $\alpha=0$ control with $\Delta j=0$. Fold clearance and the failure of the longer triangle waveform are detailed in supplementary section~\ref{app:dyn}.}
\label{fig:squid}
\end{figure}

The primary readout preserves the branch in the deterministic circuit simulation and uses a common external-flux waveform in a two-junction SQUID (figure~\ref{fig:squid}). With $j\equiv I_{\rm circ}/I_0$ and $\Delta j\equiv j(B_1)-j(B_2)$, the convergence-checked $3$--$1$--$3$ table gives $|\Delta j|=0.328$ throughout the restricted round trip $0.830\pi\leftrightarrow0.855\pi$; the independent $2$--$1$--$2$ auxiliary table gives $0.318$ (supplementary section~\ref{app:dyn}). Separately, phase-controlled CPR spectroscopy reconstructs $I_c^+(B_1)=0.30538$ and $I_c^+(B_2)=0.29171$. Their difference is a branch-conditioned CPR contrast; these extrema are not the switching currents of an unconstrained DC ramp.

An explicit ramp simulation confirms the matched-bias requirement. Releasing the clamp at $i_b=0$ lets the feedback field relax off the branch and erases the preparation. With the initial bias matched to the written state, a positive ramp gives first-departure currents $0.30778$ for $B_1$ and $0.03796$ for $B_2$; the $B_1$ value lies $0.00240$ above its static threshold because of finite-rate fold delay. The low $B_2$ departure is a destructive branch-loss signal, not a sustained-voltage switching threshold. Together, the SQUID readout of figure~\ref{fig:squid}, the write--hold test of figure~\ref{fig:whr}, and the matched-bias ramp calculations of supplementary section~\ref{app:dyn} establish deterministic branch preparation, retention, and readout within the adopted controller and circuit models.

\begin{figure}[!htbp]
\centering
\includegraphics[width=\linewidth]{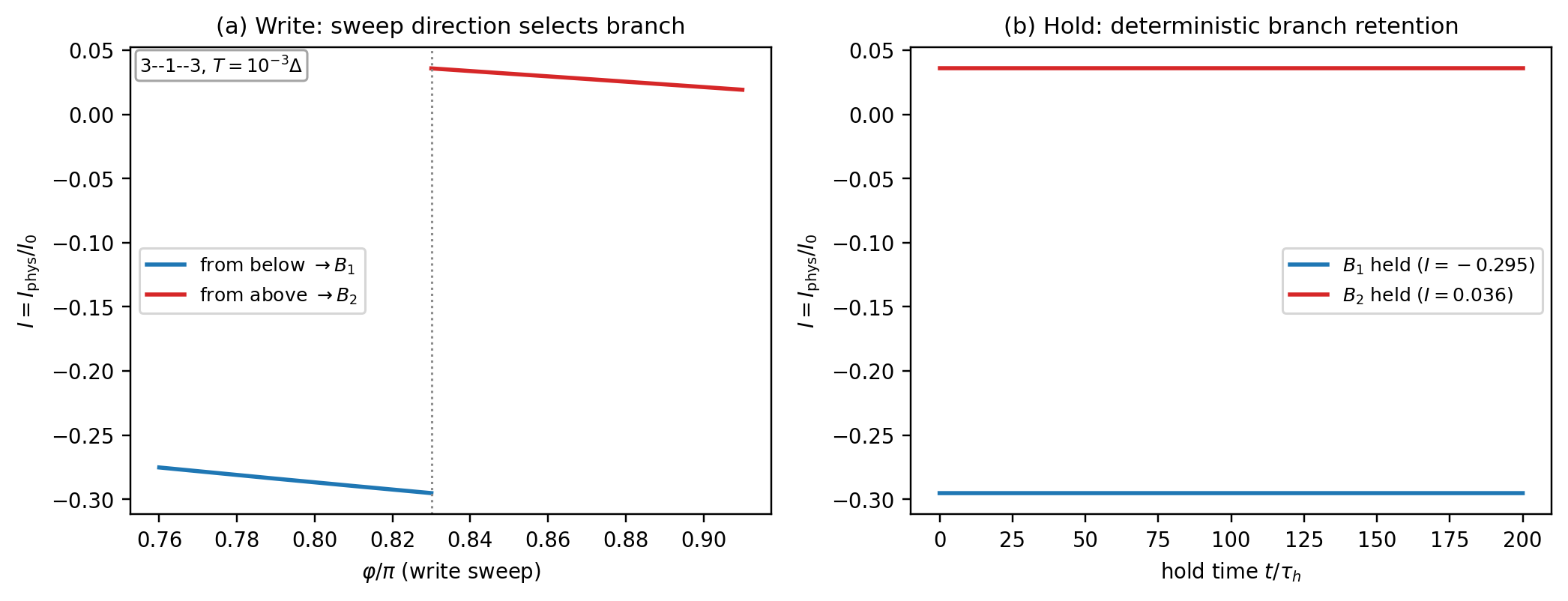}
\caption{Deterministic write-and-hold protocol on the $3$--$1$--$3$ table at $T=10^{-3}\Delta$. (a) Opposite sweep directions prepare $B_1$ and $B_2$ at the same hold phase $\varphi_0=0.83\pi$. (b) With the phase clamped and the drive removed, both states remain at their stable controller fixed points over $200\tau_h$, with current drift below $5\times10^{-7}$. This panel tests deterministic attraction; no noise-activated retention time is inferred.}
\label{fig:whr}
\end{figure}

\emph{Static--dynamic consistency.}~The reference $U=0$ branches, parity kinetics, hysteresis, write--hold trajectories, departure ramps, and cusp continuation all use a single $3$--$1$--$3$ microscopic input. The dynamical attractors coincide with the static stable roots, and finite-rate sweep jumps converge toward the continuous folds. Independent $4$--$1$--$4$ cusp anchors shift $\alpha_c(T=10^{-3}\Delta)$ by $7.3\times10^{-5}$ and $T_{\rm cusp}(\alpha=0.6)$ by $2.7\times10^{-5}\Delta$ (supplementary section~\ref{app:bath}). Continuous-phase refinement, rather than discrete-grid extrema, is used for the quoted reference CPR thresholds.

\section{Preparation-conditioned CPR nonreciprocity}
\label{sec:diode}

\begin{figure}[!htbp]
\centering
\includegraphics[width=0.81\linewidth]{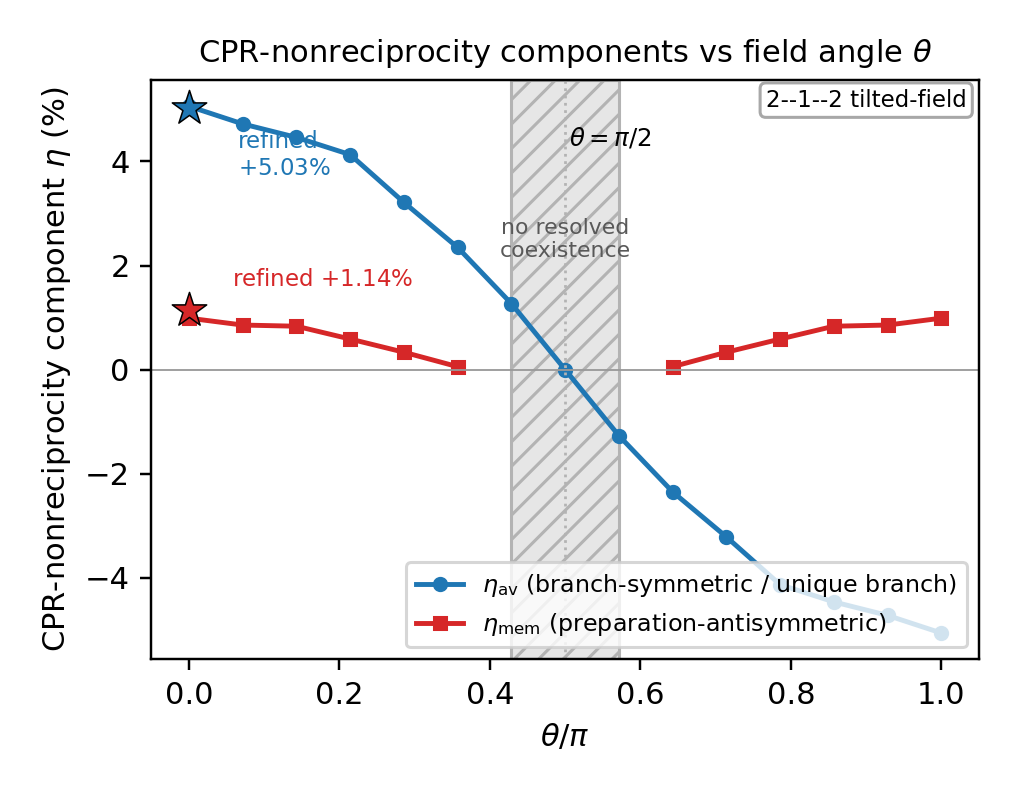}
\caption{Preparation-conditioned CPR nonreciprocity vs. field angle $\theta$. The blue curve denotes the branch-symmetric component $\eta_{\rm av}$ where two preparation branches coexist and its continuous unique-branch extension after the paths merge; $\eta_{\rm av}$ is odd about $\theta=\pi/2$. The memory component $\eta_{\rm mem}$ is even wherever the two branches coexist. Curves are the $2$--$1$--$2$ tilted-field scan; the $\theta=0$ reference markers show the continuous-phase $3$--$1$--$3$ values $\eta_{\rm av}=+5.03\%$ and $\eta_{\rm mem}=+1.14\%$. In the shaded region the red memory component is omitted as undefined rather than assigned a physical zero.}
\label{fig:theta}
\end{figure}

\emph{Operational definitions.}~Under current bias the zero-voltage state requires $i_J=-i_b$ (section~\ref{sec:dynamics}), so the prepared CPR defines $I_c^+=|\min_\varphi i_J|$ and $I_c^-=\max_\varphi i_J$ in the applied-bias convention. A positive matched-bias RCSJ ramp checks this mapping for $B_1$: its first departure occurs at $0.30778$, close to the static $I_c^+=0.30538$ with a finite-rate overshoot of $0.00240$. We do not infer the negative sustained-voltage onset from the early phase excursions of the present ramp. With $\eta=(I_c^+-I_c^-)/(I_c^++I_c^-)$ and two preparation branches $B_1,B_2$, we define branch-symmetric and branch-antisymmetric components
\begin{equation}
\eta_{\rm av} \equiv \tfrac{1}{2}\big(\eta[B_1]+\eta[B_2]\big),\qquad
\eta_{\rm mem} \equiv \tfrac{1}{2}\big(\eta[B_1]-\eta[B_2]\big).
\end{equation}
Here $\eta[B_1]$ and $\eta[B_2]$ are the CPR-extremum efficiencies constructed from the two prepared sweep paths. Their antisymmetric combination $\eta_{\rm mem}$ is a preparation-conditioned component of the CPR nonreciprocity, rather than the efficiency of a single stored state. The preparations $B_1$ and $B_2$ are history-conditioned controller states written by opposite sweep directions (section~\ref{sec:dynamics}). Where coexistence is resolved, $\eta_{\rm av}$ is their symmetric combination as defined above, and their even-/odd-connected parity identification applies inside the window. After the two paths merge onto the same unique CPR, figure~\ref{fig:theta} continues the blue curve with the corresponding unique-branch efficiency; this extension is not interpreted as an average of two distinct branches, while $\eta_{\rm mem}$ remains undefined.

\emph{Mirror-parity diagnostic.}~The mirror map $\theta \to \pi-\theta$ (which also swaps the two preparation branches $B_1 \leftrightarrow B_2$) is a proven symmetry of the model: $(\varphi, I^*)$ is a self-consistent branch of model$(\theta)$ iff $(-\varphi, -I^*)$ is one of model$(\pi-\theta)$, verified eigenvalue-by-eigenvalue to $\sim 10^{-13}$. It follows, wherever the paired preparation branches are defined, that
\begin{equation}
\eta_{\rm av}(\pi-\theta) = -\eta_{\rm av}(\theta),\;\;
\eta_{\rm mem}(\pi-\theta) = +\eta_{\rm mem}(\theta).
\end{equation}
Hence at $\theta = \pi/2$ the symmetry \emph{forces} $\eta_{\rm av} = 0$. In contrast, $\eta_{\rm mem}$ is not symmetry-forced to vanish; it is undefined in the present scan because no pair of coexisting preparation branches is resolved. We omit this point rather than assign a physical zero. The opposite mirror symmetries under $\theta\to\pi-\theta$ distinguish the preparation-conditioned component from the branch-symmetric background $\eta_{\rm av}$, which transforms as an ordinary single-branch nonreciprocity (figure~\ref{fig:theta}).

\emph{Branch-resolved critical currents.}~Continuous-phase refinement on the $3$--$1$--$3$ map gives a common $I_c^-=0.26985$, while $I_c^+(B_1)=0.30538$ and $I_c^+(B_2)=0.29171$. The common maximum lies outside the coexistence window; $B_1$ reaches the deeper interior minimum, whereas the accessible $B_2$ minimum is fixed by its fold edge. The individual CPR-extremum efficiencies are $\eta[B_1]=+6.18\%$ and $\eta[B_2]=+3.89\%$, and hence
\begin{equation}
\eta_{\rm av} = +5.03\%,\qquad \eta_{\rm mem} = +1.14\%,
\end{equation}
at $T=10^{-3}\Delta$. These are preparation-conditioned CPR metrics; they are not unconstrained current-ramp switching efficiencies.
The auxiliary $2$--$1$--$2$ table gives $\eta_{\rm av}=4.77\%$ and $\eta_{\rm mem}=1.14\%$: the branch-antisymmetric component is stable across the two discretizations, whereas the background is more lead-discretization sensitive (supplementary section~\ref{app:bath}).
The positive-bias CPR contrast is $|I_c^+(B_1)-I_c^+(B_2)|=0.01367$, or $4.58\%$ of the mean positive-bias critical current.

\emph{Primary readout and two additional observables.}~The primary deterministic branch-preserving readout is the common-waveform circulating-current contrast of figure~\ref{fig:squid}. Two secondary observables are preparation sensitive. First, phase-controlled CPR spectroscopy can reconstruct the $0.01367$ positive-bias extremum contrast and the branch-antisymmetric component $\eta_{\rm mem}$; the fold-edge $B_2$ extremum is destructive and must be acquired after repeated preparation. Second, a matched positive current ramp gives first-departure thresholds $I_{\rm dep}(B_1)=0.30778$ and $I_{\rm dep}(B_2)=0.03796$. Across $\varphi_0\in[0.830,0.855]\pi$ they vary only from $0.307779$ to $0.307787$ and from $0.037938$ to $0.037978$, respectively. This order-of-magnitude contrast is a destructive branch-departure signal, not a sustained-voltage switching-current diode.

\emph{Separability.}~At $\theta = \pi/2$ the two components have different statuses: $\eta_{\rm av}$ is forced to zero by symmetry, whereas $\eta_{\rm mem}$ is undefined because no pair of coexisting preparation branches is resolved in the present scan. This makes explicit a logical chain: coexistence $\to$ memory $\to$ (with additional field-controlled asymmetry) $\to$ the preparation-conditioned component $\eta_{\rm mem}$. The three are \emph{separable}: bistability alone provides the controller latch state, and the preparation-conditioned nonreciprocity appears only when the occupied branch is additionally non-reciprocal. The exploratory fixed-$\varepsilon_0=0$ cut of section~\ref{sec:regime} contains cells where resolved coexistence remains after $\eta_{\rm mem}$ falls below the display precision; this is illustrative rather than a gate-independent interaction trend. It distinguishes our construction from single-solution treatments in which memory and nonreciprocity are inseparable.

\section{Parameter dependence and finite-temperature closure}
\label{sec:regime}

\subsection{Gain threshold and parameter cuts}

\begin{figure}[!htbp]
\centering
\includegraphics[width=0.84\linewidth]{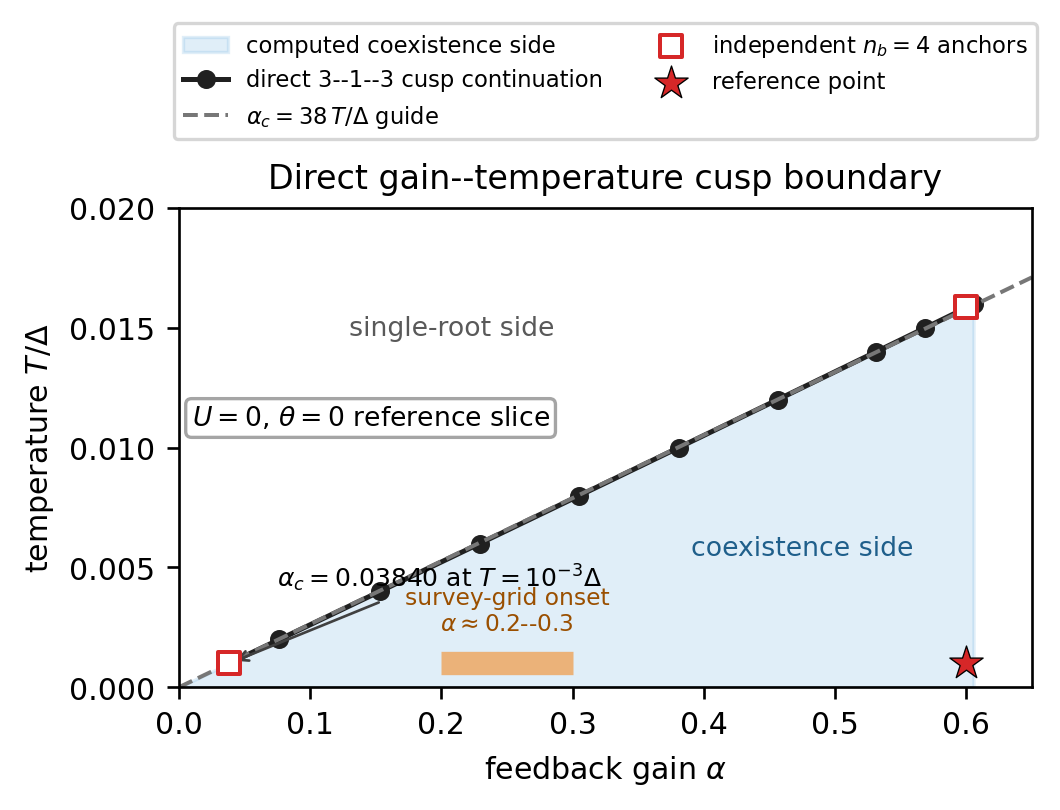}
\caption{Gain--temperature cusp boundary of the collinear reference slice. Ten filled circles are direct $3$--$1$--$3$ triple-root solves; the two open squares are independent $4$--$1$--$4$ anchors at $T=10^{-3}\Delta$ and $\alpha=0.6$. The dashed line is the slice-specific guide $\alpha_c\simeq38T/\Delta$, and shading marks the directly supported coexistence side. The labeled threshold is $\alpha_c=0.03840$ at $T=10^{-3}\Delta$; the survey-resolvable onset $\alpha\approx0.2$--$0.3$ is shown only as a grid-resolution comparison. The star marks the reference operating point.}
\label{fig:alphaT}
\end{figure}

\emph{Direct feedback threshold.}~At the collinear reference parameters and $T=10^{-3}\Delta$, direct $3$--$1$--$3$ continuation gives the continuous coexistence window $[0.8175,0.8709]\pi$ (width $0.0533\pi$) at $\alpha=0.6$ and the triple-root threshold $\alpha_c=0.03840$. This is the deterministic threshold of the stated controller model, before any device-specific noise margin (figure~\ref{fig:alphaT}).

\begin{figure}[!htbp]
\centering
\includegraphics[width=\linewidth]{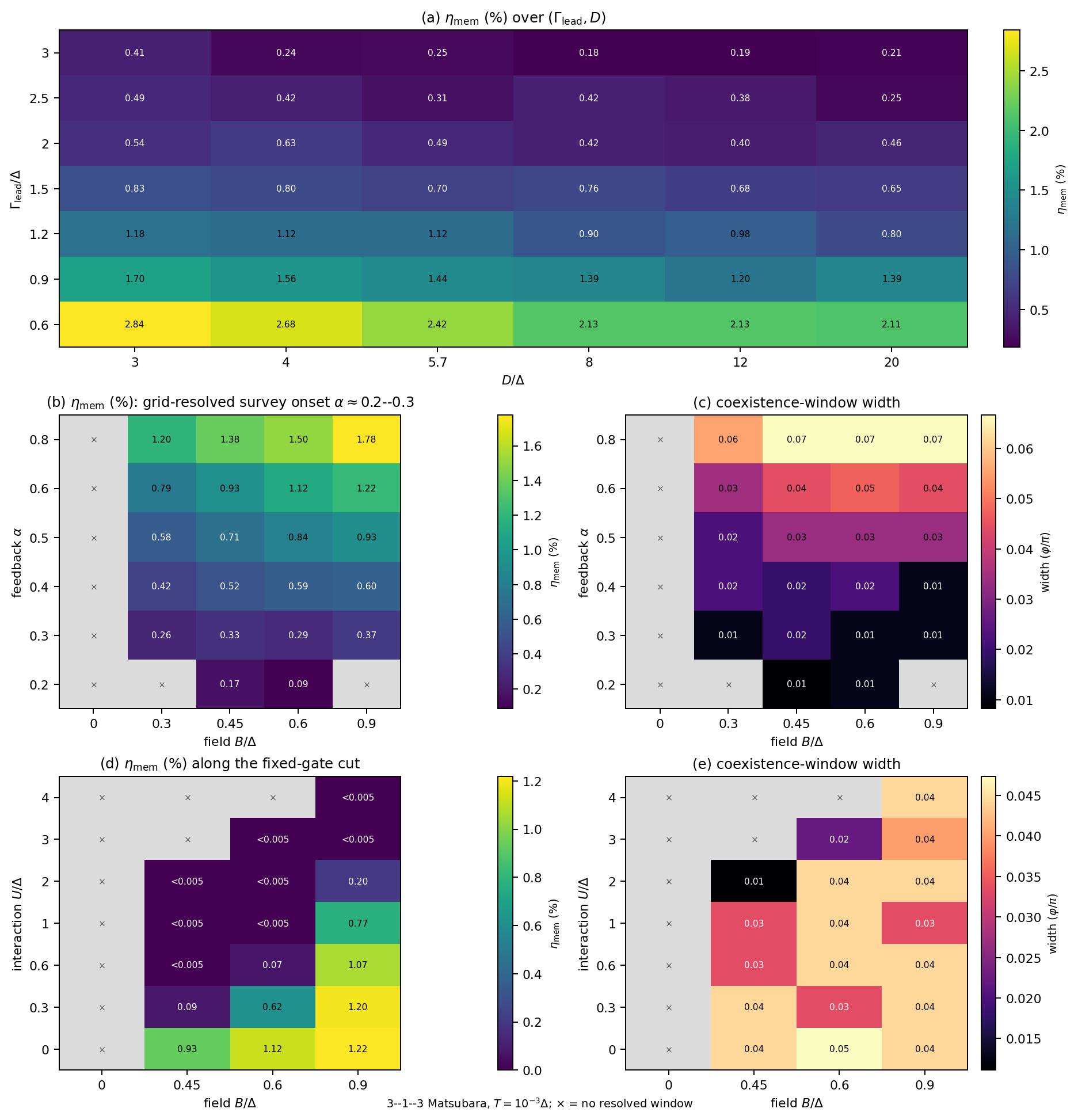}
\caption{Grid-resolved $3$--$1$--$3$ Matsubara-bath parameter cuts at $T=10^{-3}\Delta$; relaxation-stable roots satisfy $F'<1$, and each coexistence window is ED-verified at mid-window. The $82$ colored cells represent $78$ unique physical configurations after cross-cut deduplication. (a) $\eta_{\rm mem}$ in the $(\Gamma_{\rm lead},D)$ plane. (b,c) $\eta_{\rm mem}$ and coexistence-window width in the $(\alpha,B)$ plane. The onset near $\alpha\approx0.2$--$0.3$ is a grid-resolution scale rather than the minimum gain; the direct threshold is shown in figure~\ref{fig:alphaT}. (d,e) Exploratory finite-bath quantities in the $(U,B)$ plane at fixed $\varepsilon_0=0$ test persistence at selected interacting points. Gray crosses mark cells with no window resolved by the crossing-seeded search, and $<0.005$ denotes values below the displayed precision.}
\label{fig:regime}
\end{figure}

\emph{Parameter-cut survey.}~Three representative parameter cuts survey where coexistence and the preparation-conditioned CPR component are resolved (figure~\ref{fig:regime}). All displayed maps use the $3$--$1$--$3$ Matsubara bath. Every grid point is analyzed by per-root $F'<1$ classification of its self-consistent solutions. Across the three cuts, the $82$ colored window-bearing cells correspond to $78$ unique physical configurations after all cross-cut duplicates are removed. Every colored cell is additionally ED-verified at a mid-window phase: re-diagonalized bisection recovers at least two $F'<1$ stable roots in \mbox{every case}. The colored regions are therefore ED-verified at the reported mid-window level; exhaustive per-phase ED refinement is not part of the present survey.
\emph{$(\Gamma_{\rm lead},D)$ cut.}~Resolved coexistence and the preparation-conditioned CPR component appear across most of the sampled grid ($\Gamma_{\rm lead}/\Delta=0.6$--$3.0$, $D/\Delta=3$--$20$). The upper value $D/\Delta=20$ extends the sampled bandwidth but is not the true wide-band metallic limit. The controlling trend is the lead coupling: $\eta_{\rm mem}\approx+2.1\%$--$+2.8\%$ at $\Gamma_{\rm lead}/\Delta=0.6$ vs.\ $\approx+0.18\%$--$+0.41\%$ at $\Gamma_{\rm lead}/\Delta=3$. Within the sampled finite-bath models, the bandwidth trend is secondary and the effect persists across the displayed bandwidth range; continuum convergence away from the reference slice is not established.
\emph{Grid-resolved $(\alpha,B)$ survey.}~The coexistence window broadens robustly with feedback strength $\alpha$ and is generally favored by finite $B$, although its grid-resolved dependence on $B$ is weakly nonmonotonic. It first becomes resolvable on the sampled $3$--$1$--$3$ grid near $\alpha\approx0.2$--$0.3$. This onset is a survey-resolution scale, not the minimum feedback gain.

\emph{Temperature dependence and controls.}~Ten direct $3$--$1$--$3$ cusp solves from $T/\Delta=0.001$ to $0.016$ trace an approximately linear boundary, $\alpha_c(T)\simeq38\,T/\Delta$, on this parameter slice. At $T=10^{-3}\Delta$, $\alpha_c=0.03840$; at the reference gain $\alpha=0.6$, direct inversion gives $T_{\rm cusp}=0.01584\Delta$. Independent $4$--$1$--$4$ calculations give $0.03832$ and $0.01586\Delta$, respectively. The relation is therefore a slice-specific guide, not a universal coefficient. An explicit $B=0$ control over the parameter survey shows no resolved coexistence and $|\eta|\lesssim10^{-3}$; this is an empirical control over the sampled grid, not a theorem.

\emph{$(U,B)$ cut.}~Because Coulomb interactions are intrinsic to quantum dots, panels (d,e) test whether the parity-crossing-driven coexistence persists away from the noninteracting reference limit. This exploratory finite-bath survey is performed at fixed bare gate $\varepsilon_0=0$. Resolved coexistence persists at selected points through $U=3$ and, at $U=4$, only for the largest field shown, while the preparation-conditioned CPR component is often suppressed before the window disappears. Because $\delta=\varepsilon_0+U/2$ changes together with $U$, these panels combine interaction and gate-detuning effects. They establish persistence at selected interacting finite-bath points; isolating a generic interaction trend, validating the interacting closed loop in the continuum, and mapping the complete interacting phase diagram remain open.

\emph{Reference-slice cusp details.}~The reference $3$--$1$--$3$ map ($\theta=0$; thermal occupations recomputed at each $T$) gives the ten-point boundary in figure~\ref{fig:alphaT}.
At $\alpha=0.6$, the window closes at the directly solved triple root $T_{\rm cusp}^{(\theta=0)}=0.01584\Delta$, approximately $33$~mK for Al. The independent $4$--$1$--$4$ value is $0.01586\Delta$.
The cusp satisfies $F-I=0$, $\partial_I F=1$, and $\partial_I^2F=0$; it is not a grid bracket or a width cutoff.
The noncollinear $\theta=\pi/8$ closure dome below is retained as an auxiliary phase-resolved example and is not used to set the reference endpoint.
On the auxiliary $2$--$1$--$2$ temperature scan, the CPR memory component decreases before coexistence closes, while the restricted SQUID contrast remains $|\Delta j|\simeq0.317$ at $T=0.005\Delta$ (supplementary section~\ref{app:dyn}).
The resulting deterministic temperature scale lies within the dilution-refrigerator range for Al, conditional on the engineered controller and on suppressing stochastic switching not treated here.

\subsection{Phase-resolved thermal closure}

\begin{figure}[!htbp]
\centering
\includegraphics[width=0.78\linewidth]{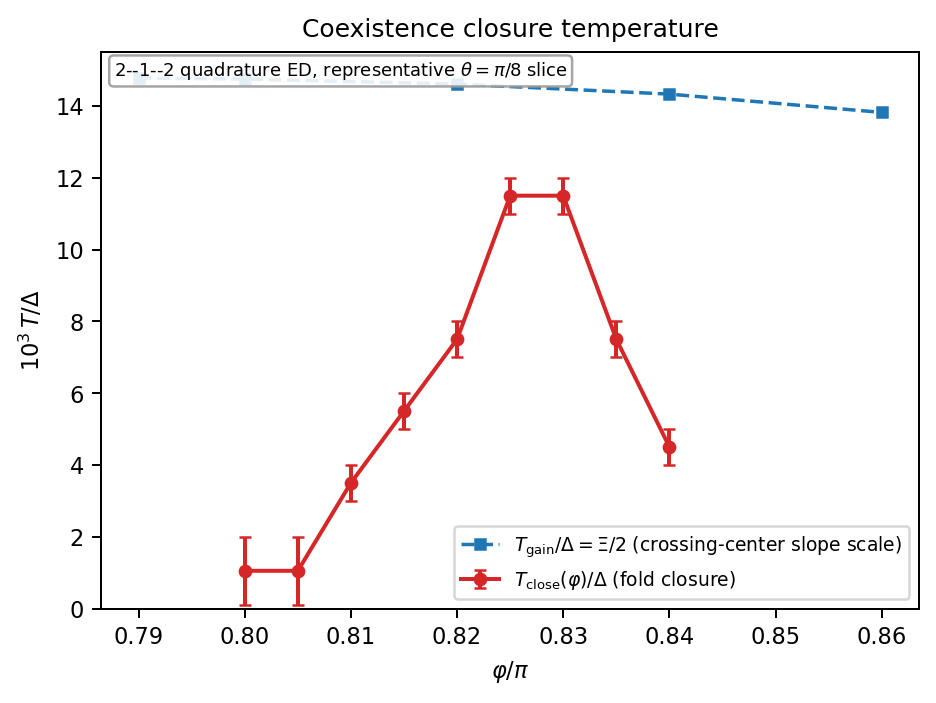}
\caption{Coexistence closure temperature. The numerically resolved $T_{\rm close}(\varphi)$ forms a dome-like curve over the sampled phase range and reaches $\max_\varphi T_{\rm close}(\varphi)\approx0.011$--$0.012\Delta$. Error bars span the last-bistable/first-monostable temperature bracket. The nearly flat crossing-center scale $T_{\rm gain}/\Delta=\Xi/2\approx\mbox{$0.014$--$0.015$}$ lies above the local closure curve; at the dome center $T_{\rm close}\approx0.78\,T_{\rm gain}$. This gain scale is not a general upper bound on closure. Data are from the $2$--$1$--$2$ quadrature finite discrete-bath ED on the representative $\theta=\pi/8$ slice.}
\label{fig:tclose}
\end{figure}

\emph{Phase-resolved finite-temperature closure.}~The parity-relaxed map has slope $F'_{T,\rm rel}(I_\times)\approx\Xi/[2(T/\Delta)]$ at the crossing center, defining the mixing-gain scale $T_{\rm gain}/\Delta=\Xi/2$ (verified at eight points to $<0.05\%$, but not a general closure bound). For the $2$--$1$--$2$ representative slice with $\theta=\pi/8$, a fine current-grid map resolves the local fold-closure temperature $T_{\rm close}(\varphi)$ over the sampled phase range (figure~\ref{fig:tclose}). Its dome-like curve reaches $\approx0.011$--$0.012\Delta$, below the gain scale; at the dome center, $T_{\rm close}\approx0.78\,T_{\rm gain}$. Thus the plateau roots escape through a fold before the mixing gain fails. The two scales are comparable, and no parametric separation is claimed. The dome maximum corresponds to $\approx23$--$25$~mK for Al, using $\Delta_{\rm Al}=180~\mu$eV ($\Delta_{\rm Al}/k_B=2.09$~K), conditional on achieving the assumed feedback gain.

\FloatBarrier
\section{Discussion}
\label{sec:discussion}

\emph{Dynamical scope.}~Under the phase-clamped feedback relaxation, the two outer roots are attractors and support sweep-direction branch selection. The audited hold and pre-onset RCSJ operating points also satisfy the phase-stiffness and Routh--Hurwitz conditions. The condition $F'<1$ alone is not a stability criterion for the fully coupled phase--feedback system. The resulting controller states form a deterministic active latch. Their common-waveform SQUID contrast and distinct CPR asymmetries provide branch observables, while the feedback-off control separates the effect from ordinary inductive hysteresis.

\emph{Relation to prior work.}~The frozen-field Hamiltonian reduces to the self-consistent tilted-field model of Cheng and Sun~\cite{cheng2023josephson}, but the present calculation resolves the complete root topology near the exact crossing rather than following a single self-consistent CPR. The same-phase coexistence also differs from geometric multivalued CPRs~\cite{bakurskiy2017current,bakurskiy2018protected}, vortex memories~\cite{golod2022demonstration}, parity-protected topological-diode proposals~\cite{legg2023parity}, and branch selection across a parameter-space $0$--$\pi$ boundary~\cite{zhang2026branch}. Passive magnetic switching follows a magnetic free energy and reciprocal Landau--Lifshitz--Gilbert dynamics~\cite{hoffman2012nonlinear,mazanik2026phase}; here the controller gain is prescribed.

\emph{Implementation and outlook.}~The feedback equation represents a current readout driving an effective Zeeman actuator, so $\alpha$, $\tau_h$, delay, and controller noise are design parameters. The gap-independent conversion is $d(\Delta h)/dI_{\rm phys}=\alpha\hbar/2e$. It maps the direct threshold $\alpha_c=0.03840$ to approximately $0.079~\mu\mathrm{eV/nA}$. The survey-resolvable scale $\alpha=0.2$ corresponds to approximately $0.4~\mu\mathrm{eV/nA}$ and a $22~\mu$eV full splitting at $|I|\simeq0.3$ for an Al-gap junction. Candidate spin-selective actuators include gate-controlled $g$ tensors, electrically controlled exchange, spin-dependent proximity fields, and coupling to a nearby magnetic element. A scalar electrostatic gate alone does not generate $\Delta h(n_\uparrow-n_\downarrow)$. A passive Edelstein implementation would instead require a causal response kernel with reciprocal damping and noise~\cite{hoffman2012nonlinear,senapati2023phase}.

The mirror parities of $\eta_{\rm av}$ and $\eta_{\rm mem}$, the gain--temperature cusp, and the circulating-current or inductive SQUID contrast are experimentally distinguishable signatures. The deterministic protocol requires $\tau_p\ll\tau_h\ll T_{\rm sw}\ll\tau_{\rm esc}$. Quantitative switching distributions and retention times require a specified noisy controller; extending that treatment to convergence-checked interacting and noncollinear maps is the principal next step.

\section{Conclusion}
\label{sec:conclusion}

The feedback loop converts an isolated fermion-parity--protected crossing into a finite interval of coexisting current branches without opening a spectral gap. In the sharp plateau limit, positive loop gain and the straddle condition determine the root topology; thermal mixing adds the finite-slope condition. Parity protection therefore does more than supply a generic nonlinearity: it removes the intrinsic crossing width and hence the local zero-temperature gain threshold, while the usable coexistence interval still shrinks with gain. Direct diagonalization establishes the branch parity and spin-polarization structure, independent bath constructions anchor the noninteracting reference calculation, and selected finite-$U$ points show that coexistence is not confined to the noninteracting limit. These interacting results remain a fixed-gate finite-bath test rather than a complete phase diagram. Under the prescribed feedback dynamics, opposite phase sweeps select the two branches, and a common-waveform SQUID protocol distinguishes them as states of an actively maintained deterministic latch.

\FloatBarrier

\section*{Data availability}
The ED current tables $i_J(\varphi, h)$, the sector-resolved tables underlying the parity-rate model, the root/fold data of every quoted critical current, and the scripts generating all figures are archived with the project and available from the authors upon reasonable request during the review process. The public deposit will also contain the Matsubara grids and fitting weights, optimized bath poles and couplings, residual definitions, and the archived NRG input/output files with provenance; it will receive a DOI upon publication.

\section*{Supplementary material}
Sections~\ref{app:model}--\ref{app:spectra} follow the references and provide the full Hamiltonian and conventions, bath and solver benchmarks, symmetry checks, coupled-circuit details, and branch-resolved spectral diagnostics.

\phantomsection

\clearpage
\pdfbookmark[0]{Supplementary material}{supplement}
\begin{center}
  {\LARGE\bfseries Supplementary material\par}
  \medskip
  {\large Feedback-induced bistability at an Andreev parity crossing\\
   in a quantum-dot Josephson junction\par}
\end{center}

\setcounter{section}{0}
\setcounter{equation}{0}
\setcounter{figure}{0}
\setcounter{table}{0}
\renewcommand{\thesection}{S\arabic{section}}
\renewcommand{\theequation}{S\arabic{equation}}
\renewcommand{\thefigure}{S\arabic{figure}}
\renewcommand{\thetable}{S\arabic{table}}
\renewcommand{\theHsection}{supp.\arabic{section}}
\renewcommand{\theHequation}{supp.\arabic{equation}}
\renewcommand{\theHfigure}{supp.\arabic{figure}}
\renewcommand{\theHtable}{supp.\arabic{table}}
\section{Model, parameters, and conventions}
\label{app:model}

\emph{Hamiltonian.}~The junction Hamiltonian and the dot term are given in equations~(1)--(2) of section~\ref{sec:model}; here we collect the remaining conventions.
Each lead is a Bardeen--Cooper--Schrieffer (BCS) superconductor of gap $\Delta$, phase $\varphi_\ell$ ($\varphi \equiv \varphi_L - \varphi_R$), half-bandwidth $D$, and hybridization $\Gamma_{\rm lead}$, represented by a finite discrete Nambu bath of levels $\{\epsilon_{\ell k}\}$ with couplings $\{V_{\ell k}\}$ (section~\ref{app:bath}):
\begin{equation}
H_{\rm lead}^\ell = \sum_{k\sigma}\epsilon_{\ell k} c^\dagger_{\ell k\sigma}c_{\ell k\sigma}
+ \sum_k \big(\Delta\, e^{-i\varphi_\ell}\, c^\dagger_{\ell k\uparrow}c^\dagger_{\ell k\downarrow} + \text{H.c.}\big).
\end{equation}
The dot--lead hybridization is \emph{spin-diagonal} (spin-conserving) and carries no spin--orbit term:
\begin{equation}
H_{\rm hyb}^\ell = \sum_{k\sigma}\big(V_{\ell k}\, d^\dagger_\sigma c_{\ell k\sigma} + \text{H.c.}\big).
\end{equation}
The dot carries an interacting level in a \emph{tilted} Zeeman field $\mathbf B = B(\sin\theta,0,\cos\theta)$ at angle $\theta$ to the spin quantization axis.
Written in spin operators, the Zeeman term is $2B(\cos\theta\,S_z+\sin\theta\,S_x)$. With our normalization, $\varepsilon_{\uparrow/\downarrow}=\varepsilon_0\pm B\cos\theta$ at $h=0$, so $B$ is half the dot level splitting. Including feedback, the coefficient of $Q=n_\uparrow-n_\downarrow$ is $B\cos\theta+\Delta h=B\cos\theta+\Delta\alpha I$, and the full longitudinal splitting is $2(B\cos\theta+\Delta\alpha I)$.

The only spin--flip amplitude is the transverse component $B\sin\theta\,(d^\dagger_\uparrow d_\downarrow+\text{H.c.})$. It is a dot-local Zeeman term, not a Rashba spin--orbit term in the spin-conserving hybridization, and has the same tilted-field structure as the self-consistent model of Cheng and Sun~\cite{cheng2023josephson}.

\emph{Gauge of the transverse term.}~A spin-dependent phase may be written as $B\sin\theta\,e^{-i\chi}d^\dagger_\uparrow d_\downarrow+\text{H.c.}$, but $\chi$ is pure gauge. The joint transformation $d_\sigma\to e^{i\sigma\lambda}d_\sigma$ and $c_{\ell k\sigma}\to e^{i\sigma\lambda}c_{\ell k\sigma}$ shifts $\chi\to\chi+2\lambda$ while leaving the $s$-wave pairing, the hybridization, and all other terms invariant, so all $\chi$ are unitarily equivalent at fixed lead phases.

The reference implementation sets $\chi=\varphi_L-\varphi_R$. Replacing it by $\chi=0$ reproduces the spectrum to $10^{-13}$, while the transverse term contributes only $\sim10^{-16}$ to the Hellmann--Feynman current $\langle-\partial_{\varphi_L}H\rangle$. We therefore display the $\chi=0$ gauge, in which the static tilted field carries no supercurrent.

The transverse term is active only for $\theta\ne0$; at the collinear point $\theta=0$ used for all many-body coexistence data, it vanishes and $S_z$ is conserved.

The junction is closed by $H_{\rm fb}=+\Delta h\,Q=+\Delta\alpha I\,Q$, giving feedback-induced shifts $\delta\varepsilon^{\rm fb}_{\uparrow/\downarrow}=\pm\Delta\alpha I$. Here $h=\alpha I$ and $I\equiv i_J\equiv\langle-\partial H/\partial\varphi_L\rangle_h/\Delta=I_{\rm phys}/I_0$ (section~\ref{sec:model}).

The self-consistency condition is $I=F(I)$, and the phase gauge is $\varphi_L=\varphi/2$, $\varphi_R=-\varphi/2$. The Jordan--Wigner string signs and the full sparse construction follow the reference implementation.

\emph{Geometry and sectors.}~Reference $U=0$ statics, dynamics, cusp boundary, and primary superconducting quantum interference device (SQUID) readout use the $3$--$1$--$3$ Matsubara bath. At $U=0$, parity-projected Bogoliubov--de Gennes (BdG) calculations are exactly equivalent to finite-bath exact diagonalization (ED) and are validated against explicit parity-block ED. The $2$--$1$--$2$ bath is reserved for the tilted-field and noncollinear thermal scans and explicitly labeled auxiliary SQUID, circuit, or switching checks. Finite-$U$ collinear calculations use conserved-$q$ ED; $\theta\ne0$ requires the full spin-mixed problem. Table~\ref{tab:params} lists the reference parameters.

\begin{table}[!htbp]
\small
\caption{Physical parameters of the reference calculation (energies in units of $\Delta$); $D$ is the lead half-bandwidth.}
\label{tab:params}
\centering
\begin{tabular}{lccccccc}
\hline
set & $U$ & $\varepsilon_0$ & $B$ & $\Gamma_{\rm lead}/\Delta$ & $D/\Delta$ & $\alpha$ & $\theta$ \\
\hline
reference & $0$ & $0$ & $0.6$ & $1.2$ & $5.7$ & $0.6$ & $0$ \\
\hline
\end{tabular}
\end{table}

\section{Finite-bath convergence and independent method benchmarks}
\label{app:bath}

The reference continuum BCS lead has $\Gamma_{\rm lead}=1.2\Delta$ and half-bandwidth $D=5.7\Delta$ and is represented by a finite discrete bath in the ED~\cite{caffarel1994exact,liebsch2012temperature}. At $U=0$ we test this lead with two independent continuum-matched bath constructions. At finite $U$ we separately test the Matsubara-ED methodology against an open-loop numerical renormalization group (NRG) strong-correlation benchmark with its own explicitly stated lead and gate parameters (table~\ref{tab:nrg}); that benchmark is not a reference closed-loop calculation.

\emph{Two independent discretizations of the same lead.}~(i) A \emph{Matsubara-fitted} bath fixes the bath parameters by a least-squares fit of the hybridization function $\Delta_{\rm hyb}(i\omega_n)$ on the imaginary axis, where the kernel is smooth (no branch cut), so few poles represent the static thermodynamic problem accurately. (ii) A \emph{real-frequency mapped Gauss--Legendre} bath places Nambu levels on the real axis under a $\sinh$ map clustering points at the gap edge $\pm\Delta$. These discretize the \emph{same} continuum lead on \emph{different} axes; their agreement is a cross-method convergence test that a same-family bath-size ladder cannot provide.
The exact Matsubara grids, fitting weights, optimized bath poles and couplings, and residual definitions for the reference $3$--$1$--$3$ and $4$--$1$--$4$ fits are included in the archived data package.

\begin{figure}[!htbp]
\centering
\includegraphics[width=\linewidth]{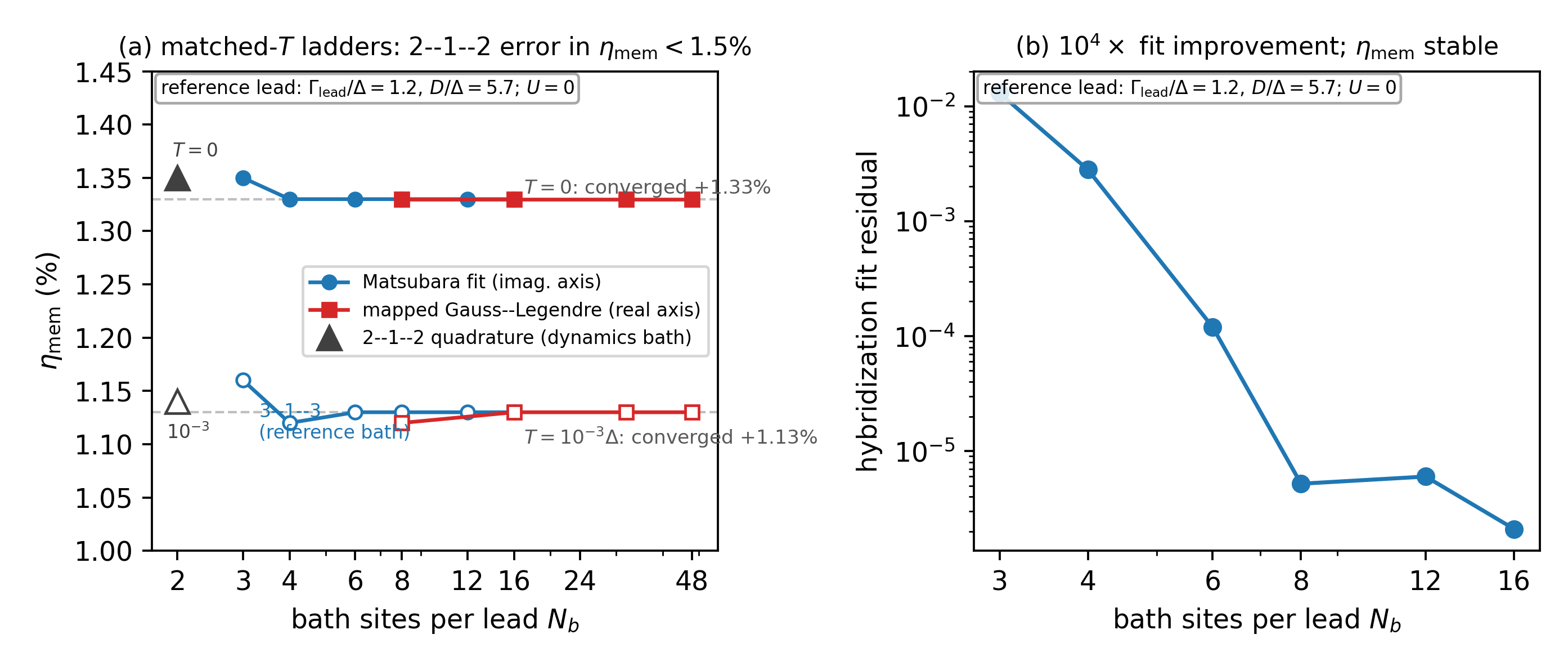}
\caption{Static bath convergence for the reference lead at matched temperatures. Matsubara-fitted and independently mapped Gauss--Legendre discretizations converge to the same $\eta_{\rm mem}$, while the hybridization-fit residual decreases by four orders of magnitude. The $2$--$1$--$2$ triangles are retained as an auxiliary comparison, not as the reference dynamics input. Core $3$--$1$--$3$ table-overlap, parity-sector, and $4$--$1$--$4$ cusp checks are reported in the text.}
\label{fig:bathconv}
\end{figure}

\emph{Bath convergence (figure~\ref{fig:bathconv}).}~At $U=0$, Matsubara-fitted and independently mapped Gauss--Legendre baths converge in bath size and to each other at matched temperature. At $T=0$ they give the same static window $[0.815,0.874]\pi$ and $\eta_{\rm mem}=1.33\%$; at $T=10^{-3}\Delta$ the converged window is approximately $[0.818,0.869]\pi$. The continuous $3$--$1$--$3$ reference map refines this to $[0.81754,0.87086]\pi$ and gives $\eta_{\rm mem}=1.14\%$; the corresponding grid-level convergence analysis rounds the same quantity to $1.13\%$. Its extended current table agrees with an independently generated $3$--$1$--$3$ static table to $1.8\times10^{-8}$ on the overlap, and reconstructing the relaxed current from the parity sectors changes it by at most $1.3\times10^{-8}$. Explicit parity-block ED validates the parity-projected BdG sector free energies to $5.3\times10^{-15}$ and currents to approximately $10^{-10}$ at test points. Finally, independent $4$--$1$--$4$ cusp anchors change $\alpha_c(T=10^{-3}\Delta)$ by $7.3\times10^{-5}$ and $T_{\rm cusp}(\alpha=0.6)$ by $2.7\times10^{-5}\Delta$. The coarser $2$--$1$--$2$ table gives nearly the same $\eta_{\rm mem}$ but visibly shifted folds, which is why it is no longer used for the reference dynamics.

\emph{Finite-$U$ method benchmark.}~We compare the Matsubara-fitted ED bath with an independent Wilson-chain NRG benchmark~\cite{wilson1975renormalization,bulla2008numerical}, implemented with the NRG Ljubljana code~\cite{zitko2021nrgljubljana}, for an open-loop CPR across the singlet--doublet transition (table~\ref{tab:nrg}). The benchmark is particle--hole symmetric, with $\varepsilon_0=-U/2$, $B=h=0$, $\Gamma_{\rm lead}/\Delta=0.5$, $D/\Delta=20$, and $T/\Delta=0.02$. It does not evaluate $i_J(\varphi,h\ne0)$ or solve the closed-loop fixed-point problem.

Across $U/\Delta=0.5$--$8$, the four-pole-per-lead ED and the stated single-$z$ NRG run differ by a resolvable-grid relRMSE of $0.13$--$2.85\%$, and both locate the sampled sign change between $U/\Delta=3$ and $3.5$. These numbers are intermethod discrepancies for the stated settings, not uncertainty estimates relative to an exact continuum reference: the NRG calculation uses $\Lambda=2$, one twist $z=1$, no $z$ averaging, and no displayed $\Lambda$ or kept-state extrapolation.

This comparison is an independent open-loop method benchmark; it is not a validation of the closed-loop interacting parameter cut.

A limited closed-loop cross-bath spot check at $(U,B)=(1,0.6)$ and $(2,0.6)$ gives the same grid-resolved window boundaries for $n_b=3$ and $4$, with $\eta_{\rm mem}$ below the grid precision. Because neither point has a resolved nonzero memory component and a full $(\varphi,h)$ comparison is absent, this check supports only the exploratory status assigned to the finite-$U$ panels.

\begin{table}[!htbp]
\small
\caption{Finite-$U$ open-loop NRG benchmark of the Matsubara-fitted ED bath at particle--hole symmetry: $\varepsilon_d\equiv\varepsilon_0=-U/2$, $B=h=0$, $\Delta=0.05$, $T=0.001$ ($T/\Delta=0.02$), $\Gamma_{\rm lead}=0.025$ ($\Gamma_{\rm lead}/\Delta=0.5$), and $D=1$ ($D/\Delta=20$). NRG: archived NRG Ljubljana \texttt{ONE/SDS} superconducting-dot model dataset, Wilson-chain discretization $\Lambda=2$, a single twist $z=1$ (no $z$ averaging), and $1200$ kept states. ED: $n_b=4$ poles per lead, Matsubara fit $\epsilon_k/\Delta=\{\pm1.062,\pm8.538\}$, hybridization residual $1.9\times10^{-2}$. Here $i_{1,{\rm fit}}$ is the $\sin\varphi$ coefficient of a three-sine least-squares fit on the shared resolvable subset, not a full-period Fourier coefficient; its tabulated normalization is the current unit $2e\Delta/\hbar$. The relRMSE is the relative RMS current error on the same subset ($n_{\rm ok}/19$ points). This table is a method benchmark, not a feedback-self-consistency calculation.}
\label{tab:nrg}
\centering
\begin{tabular}{ccccc}
\hline
$U/\Delta$ & $i_{1,{\rm fit}}^{\rm NRG}$ & $i_{1,{\rm fit}}^{\rm ED}$ & relRMSE & $n_{\rm ok}/19$ \\
\hline
$0.5$ & $+0.3304$ & $+0.3302$ & $0.13\%$ & $15$ \\
$1.0$ & $+0.3195$ & $+0.3194$ & $0.17\%$ & $13$ \\
$2.0$ & $+0.1760$ & $+0.1784$ & $0.50\%$ & $13$ \\
$2.5$ & $+0.1225$ & $+0.1253$ & $0.81\%$ & $13$ \\
$3.0$ & $+0.0119$ & $+0.0151$ & $1.31\%$ & $11$ \\
$3.5$ & $-0.0617$ & $-0.0572$ & $2.85\%$ & $11$ \\
$5.0$ & $-0.0475$ & $-0.0461$ & $2.39\%$ & $19$ \\
$8.0$ & $-0.0306$ & $-0.0304$ & $0.79\%$ & $19$ \\
\hline
\end{tabular}
\end{table}

\section{Root-resolved search and solver-artifact taxonomy}
\label{app:solver}

A single-solution self-consistent iterator returns one convergent value without flagging that a multivalued or steep interval was mishandled---a systematic hazard for feedback-transport calculations. We therefore keep three independent notions separate: self-consistency $F(I^*) = I^*$; relaxation stability under the feedback relaxation $F'(I^*) < 1$; and Picard convergence $|F'(I^*)| < 1$. These do not coincide, giving three root classes: \textbf{S-roots} ($|F'| < 1$), relaxation-stable and Picard-convergent (the conservative core); \textbf{M-roots} ($F' > 1$), the relaxation-unstable fold middle; and \textbf{Z-roots} ($F' \ll -1$), genuine and relaxation-stable but Picard-divergent---the ``artifact'' label applies only to the iterator's oscillating recorded value, never to the root itself.

\emph{True-residual root finder.}~Every sign change of $g = F - I$ on an adaptively refined grid (a backbone grid plus refinement seeded at all parity-resolved crossings $E_{\rm even,\min} - E_{\rm odd,\min} = 0$) is bisected to the true root by re-diagonalizing $F$. The residual gate $|F(I^*) - I^*| < \epsilon$ and the slope $F'$ are computed on the \emph{true} map at the converged root, not on an interpolant, because an interpolated residual is amplified by $|F'|$ at a steep root and would spuriously reject a real Z-root. The auxiliary $2$--$1$--$2$ root-taxonomy audit uses $\epsilon=2\times10^{-4}$, whereas the direct $3$--$1$--$3$ middle roots used for the reference dynamics are bisected to $|g|<10^{-9}$. For example, the auxiliary $2$--$1$--$2$ reference-parameter set at $\varphi = 1.208\pi$ has $F'=-1093$; full bisection recovers this genuine self-consistent solution, whereas a residual gate evaluated at an interpolated candidate deletes it.

\emph{Existence is not completeness.}~A boundary-existence sanity check (a boundary sign change must yield $\ge 1$ root) is reported and passes ($n_{\rm Miss}=0$) for all cases, but it is an existence check, not a completeness proof: it does not exclude same-sign root pairs, tangent roots, unresolved narrow S-folds, or same-parity smooth multiple roots. Because the static survey is seeded by the exact inter-parity crossing, it probes parity-crossing--driven coexistence and gives a conservative lower bound; same-parity in-sector multiroots are outside its coverage. The per-root $F'<1$ count covers the full grid, and all $82$ colored window-bearing cells ($78$ unique physical configurations after cross-cut deduplication) are ED-verified at a mid-window phase by re-diagonalized bisection with $F'<1$ (section~\ref{sec:regime}). The survey acceptance gate was $5\times10^{-3}$, whereas the largest recorded true residual in the complete historical $84$-tag verification table is $3.13\times10^{-10}$; the $82$ displayed cells form a subset of that table. Pseudo-arclength continuation of $g=\partial_Ig=0$ to detect tangent and same-parity folds is not part of the present search.

\section{Symmetry theorems and numerical verification}
\label{app:symm}

Three exact symmetries underlie the main-text claims; each is verified numerically at the stated tolerance.

\emph{(i) Parity protection.}~In the parity eigenbasis the inter-parity block of $H$ vanishes identically, $\lVert H_{eo}\rVert_F = 0$, to machine precision across the survey. A phase-driven inter-parity crossing is therefore exact: no parity-conserving perturbation can hybridize the sectors and generate an avoided-crossing gap. Feedback instead unfolds this exact crossing into a finite coexistence interval in \emph{solution space}; it does not open the spectrum.

\emph{(ii) Reciprocity at $\alpha = 0$.}~In the $\chi = 0$ gauge (section~\ref{app:model}) every matrix element of $H$ in the occupation-number basis is real \emph{except} the pairing $\Delta e^{-i\varphi_\ell}$; the level energies, $U$, the tilted field $2B(\cos\theta\,S_z+\sin\theta\,S_x)$, and the spin-conserving tunneling (with its Jordan--Wigner signs) are all real. Let $\mathcal K$ be complex conjugation in this basis. Conjugation reverses only the pairing phases, so at \emph{fixed} dot parameters
\begin{equation}
\mathcal K\, H(\varphi;\theta)\,\mathcal K^{-1} = H(-\varphi;\theta),
\end{equation}
giving $E_n(\varphi) = E_n(-\varphi)$ and $I(-\varphi) = -I(\varphi)$: at $\alpha = 0$ there is no anomalous $\varphi_0$ and no diode, for any $B$ and $\theta$ (verified $\lVert I(\varphi)+I(-\varphi)\rVert \lesssim 10^{-13}$ across the survey). \emph{Why $\alpha \ne 0$ lifts this.}~$\mathcal K$ relates the frozen-field current, $i_J(-\varphi, h) = -i_J(\varphi, h)$, but self-consistency couples the current to the \emph{total} dimensionless longitudinal spin bias $(B/\Delta)\cos\theta + \alpha I$ [the coefficient of $Q$ in $H/\Delta$; the physical level splitting is $2(B\cos\theta + \Delta\alpha I)$, section~\ref{app:model}]. Mapping $(\varphi, I^*) \to (-\varphi, -I^*)$ flips the feedback part $\alpha I$ while the fixed longitudinal field $(B/\Delta)\cos\theta$ does not flip; the two are exchanged only if $B\cos\theta = 0$. Hence the $\mathcal K$-image of a self-consistent branch is \emph{not} a same-$\theta$ solution but a branch of the $\theta \to \pi-\theta$ model [flipping $B\cos\theta$ is exactly the mirror of part (iii)]. A branch-symmetric or unique-branch diode background therefore requires \emph{both} $\alpha \ne 0$ and $B\cos\theta \ne 0$; the $B = 0$ control is reciprocal (section~\ref{sec:regime}), and the surviving exact constraint is the $\theta \to \pi-\theta$ pairing, not a same-$\theta$ reciprocity. At $B\cos\theta=0$ the full solution set remains reciprocal under the branch-exchanging map above, whereas a branch-antisymmetric component $\eta_{\rm mem}$ is symmetry-allowed whenever coexistence exists (section~\ref{sec:diode}). At $\alpha=0$ the closure also has no current dependence, so it cannot unfold the isolated zero-temperature degeneracy into a finite coexistence interval, as detailed in section~\ref{sec:alpha0}.

\emph{(iii) Mirror parity in $\theta$.}~Let $\mathcal R$ be the \emph{global} $\pi$ spin rotation about the transverse ($x$) axis, acting on the dot \emph{and} on every lead orbital; it leaves the spin-scalar hybridization and kinetic terms and the $s$-wave singlet pairing invariant (a dot-\emph{only} spin flip would not preserve the spin-diagonal hybridization). Set $\mathcal A = \mathcal R\,\mathcal K$. Under $\mathcal R$ the collinear field flips, $B\cos\theta\,Q \to -B\cos\theta\,Q$, while the transverse term $B\sin\theta\,(d^\dagger_\uparrow d_\downarrow + \text{H.c.})$ is preserved; combined with $\mathcal K$ (which conjugates the phases) and evaluated at reversed phase this gives, term by term,
\begin{equation}
\mathcal A\, H_\theta(\varphi)\,\mathcal A^{-1} = H_{\pi-\theta}(-\varphi),
\end{equation}
because $\cos(\pi-\theta) = -\cos\theta$ and $\sin(\pi-\theta) = \sin\theta$ absorb the flip and conjugation exactly. Hence $(\varphi, I^*)$ is a self-consistent branch of model$(\theta)$ iff $(-\varphi, -I^*)$ is one of model$(\pi-\theta)$ (the map also swaps the preparation branches $B_1 \leftrightarrow B_2$), verified eigenvalue-by-eigenvalue to $\sim 10^{-13}$. These mirror relations yield the odd/even transformation laws of section~\ref{sec:diode}; their distinct consequences at $\theta=\pi/2$ are discussed there.

\section{Loop-gain criterion and coupled-dynamics implementation}
\label{app:dyn}

\emph{Parity-rate implementation.}~For figure~\ref{fig:parity} we evolve the odd-sector weight and feedback field according to
\begin{align}
\tau_p\dot P_o &= P_o^{\rm eq}(\varphi,h)-P_o,\\
P_o^{\rm eq}(\varphi,h) &= \left[1+\exp\!\left(\frac{\mathcal F_o-\mathcal F_e}{T}\right)\right]^{-1},\\
\tau_h\dot h &= -h+\alpha\big[(1-P_o)i_e(\varphi,h)+P_o i_o(\varphi,h)\big].
\end{align}
The sector currents $i_e,i_o$ and free-energy difference $\mathcal F_o-\mathcal F_e$ are obtained from parity-projected $3$--$1$--$3$ BdG at $T=10^{-3}\Delta$. The sector table covers $I=h/\alpha\in[-0.35,0.08]$ and the full phase period; the relaxed current reconstructed from it agrees with the independent static table to $1.3\times10^{-8}$. Explicit parity-block ED provides a machine-precision validation of the projection at representative points.

We set $\tau_h=1$, prepare at $\varphi=0.76\pi$, and sweep $0.76\pi\to0.91\pi\to0.76\pi$ with $T_{\rm sw}=600\tau_h$ per leg. The representative fast, intermediate, and frozen cases use $\tau_p/\tau_h=10^{-2}$, $100$, and $10^{12}$; both $P_o(0)=0$ and $1$ are shown for the frozen case. A logarithmic scan covers $10^{-2}\le\tau_p/\tau_h\le10^3$. Integration uses \texttt{ode15s}, $\mathrm{RelTol}=2\times10^{-9}$, $\mathrm{AbsTol}=2\times10^{-11}$, and maximum step $\tau_h$.
\emph{Two-state loop-gain criterion.}~Near the crossing the two fixed-parity currents $i_1, i_2$ and spins $s_1, s_2 \equiv \langle S_z\rangle$ enter the self-consistent map through the feedback $h = \alpha I$. Linearizing the closure about the crossing gives the loop gain $\Xi = \alpha (i_2 - i_1)(s_1 - s_2)$; $\Xi > 0$ is the condition for the loop to self-amplify, and the straddle condition $(I_\times-i_1)(I_\times-i_2)<0$ places the crossing current between the plateaus so that two coexisting plateau roots exist; finite-temperature smoothing supplies the unstable middle root when the thermal-map gain exceeds unity. $\Xi$ is intrinsic to the $I$-closure, independent of sign conventions. The two-state limit (a single transverse inter-parity crossing, two isolated states, continuous plateau maps) is assumed; outside it, $\Xi > 0$ and straddle do not by themselves exclude additional same-sector roots (section~\ref{sec:mechanism}).

\emph{Crossing-center gain scale.}~The parity-relaxed thermal map $F_{T,\rm rel}(I) = \sum_n w_n(T)\, i_n$ has slope at the crossing center $F'_{T,\rm rel}(I_\times) = \tfrac{1}{2}(i'_e + i'_o) + \Xi/[2(T/\Delta)]$, where the plateau-slope term $\tfrac{1}{2}(i'_e + i'_o)$ is numerically negligible against the $\Xi/[2(T/\Delta)]$ divergence at the crossing; this defines the crossing-centered mixing-gain scale $T_{\rm gain}/\Delta = \Xi/2$, with the dimensionless-temperature form verified at eight representative points to $<0.05\%$. This is a gain scale at the crossing center, \emph{not} a claim about the closure itself: for the $\theta=\pi/8$ slice the local fold boundary $T_{\rm close}(\varphi)$ lies systematically below the gain scale, with $T_{\rm close}\approx0.78\,T_{\rm gain}$ at the dome center---comparable in magnitude, so no parametric separation is claimed (section~\ref{sec:regime}).

\emph{Implementation notes.}~The matched-bias RCSJ calculation and its hold/pre-onset stability audit use $\beta_c=0.05$ and $\tau_h=1$. The reference dynamics uses the extended $3$--$1$--$3$ current table over $I\in[-0.38,0.38]$ and the full phase period. On the calculation grid it agrees with the independently generated static table to $1.8\times10^{-8}$. The sign $\varsigma=-1$ follows from the current and phase conventions and passes the fixed-$h$ energy-monotonicity check; stationarity is $i_b=-i_J$.

A slow-ramp simulation first establishes the matched-bias condition. Before ramping, the bias must equal the held branch current, $i_b=-I^*$; releasing the phase clamp at $i_b=0$ instead lets $h$ relax toward zero and erases the memory during the transient.

For a positive matched-bias ramp at rate $10^{-4}$, $B_1$ first departs at $i_b=0.30778$, compared with the static threshold $0.30538$; the $0.00240$ excess is finite-rate fold delay. The shallow $B_2$ preparation departs at $0.03796$. Early excursions found in the opposite ramp direction are not classified as a sustained-voltage onset, so the static negative CPR extremum $0.26985$ is not presented as a dynamically verified switching value.

After branch departure the preparations can merge onto the same global trajectory. Accordingly, the large phase-constrained CPR contrast is not claimed as an unconstrained DC switching-current contrast; the low-bias $B_2$ departure is instead a destructive branch-loss readout.

Across $\varphi_0\in[0.830,0.855]\pi$, the positive-ramp first-departure thresholds span $0.307779$--$0.307787$ for $B_1$ and $0.037938$--$0.037978$ for $B_2$. The contrast is therefore insensitive to hold phase over the validated branch-preserving interval.

\emph{Table and bath checks.}~The extended and independently generated $3$--$1$--$3$ current tables agree to $1.8\times10^{-8}$ over their common grid, and the parity-sector reconstruction agrees to $1.3\times10^{-8}$. Reducing the finite-difference step in the cusp derivatives changes $\alpha_c(T=10^{-3}\Delta)$ by $1.6\times10^{-9}$ and the inverted $T_{\rm cusp}(\alpha=0.6)$ by $6.0\times10^{-6}\Delta$. The independent $4$--$1$--$4$ anchor shifts are quoted in section~\ref{app:bath}.

\emph{Numerical convergence and extremum refinement.}~Direct reevaluation of the two stable roots at $\varphi=0.83\pi$ gives residuals below $5\times10^{-8}$. The dynamic jump locations lie within $8\times10^{-4}\pi$ of the static folds at the stated sweep rate, and the hold-current drift stays below $5\times10^{-7}$ over $200\tau_h$. Continuous-phase extrema and triple-root cusps are evaluated on interpolants whose independent table and bath checks are stated above; quoted precision is restricted accordingly.

\emph{Full linear stability (Routh--Hurwitz).}~Linearizing the coupled system about a zero-voltage fixed point $(\varphi^*, \dot\varphi = 0, h^*)$, with $a \equiv \partial_\varphi i_J$ and $b \equiv \partial_h i_J$ evaluated there (so $F' = \alpha b$), the characteristic polynomial is $\lambda^3 + c_2\lambda^2 + c_1\lambda + c_0$ with
\begin{equation}
c_2 = \frac{1}{\beta_c} + \frac{1 - \alpha b}{\tau_h},\;\;
c_1 = \frac{1 - \alpha b}{\beta_c\tau_h} - \frac{a}{\beta_c},\;\;
c_0 = \frac{-a}{\beta_c\tau_h},
\end{equation}
and stability requires $c_2 > 0$, $c_0 > 0$, and $c_2 c_1 > c_0$. The first two have transparent meaning: $c_0 > 0 \Leftrightarrow \partial_\varphi i_J < 0$ (positive Josephson phase stiffness in this sign convention), and $c_2 > 0$ is guaranteed by $F' < 1$. The third, $c_2 c_1 > c_0$, is a genuine additional damping condition: it can fail for steep roots ($|a|$ large) at large $\beta_c$ with slow feedback, in which case the fixed point loses stability through a Hopf bifurcation (an oscillatory instability of the coupled phase--feedback system) rather than a saddle-node---the phase-clamped criterion $F' < 1$ alone does not exclude this. The pre-onset zero-voltage operating points used in this paper (the hold points) satisfy the three conditions strictly with the quoted $\beta_c = 0.05$, $\tau_h = 1$; at a ramp onset the state sits at the saddle-node, where $a = \partial_\varphi i_J \to 0$ and hence $c_0 \to 0^+$---the marginal boundary of the stability region, as it must be. The present stability audit covers these quoted operating points; a full window-wide scan is not included.

\emph{Convention table and sign checks.}~Table~\ref{tab:conv} fixes the orientation conventions. Energy monotonicity verifies $\varsigma=-1$; the positive matched-bias ramp reproduces the static $B_1$ threshold within finite-rate fold delay; the field-angle scan obeys the required odd/even mirror laws; and the free-junction and loop equations use the same sign convention.

\begin{table}[!htbp]
\small
\caption{Orientation conventions (all quantities dimensionless; currents in units of $2e\Delta/\hbar$).}
\label{tab:conv}
\centering
\begin{tabular}{ll}
\hline
$\varphi$ & $\varphi_L - \varphi_R$; gauge $\varphi_L = \varphi/2 = -\varphi_R$ \\
$I\equiv i_J$ & dimensionless junction current \\
$j\equiv I_{\rm circ}/I_0$ & normalized SQUID-loop circulating current \\
$i_b$ & applied bias; $\beta_c\ddot\varphi{+}\dot\varphi = i_b - \varsigma\,i_J$ ($\varsigma{=}-1$) \\
$V$ & $\propto \dot\varphi$ (positive for increasing phase) \\
stationarity & $i_b = -i_J$ (zero voltage) \\
$I_c^+$ & $|\min_\varphi i_J|$, positive-bias; branch dependent \\
$I_c^-$ & $\max_\varphi i_J$, negative-bias; branch-common \\
$\eta[B_j]$ & $[I_c^+(B_j) - I_c^-]/[I_c^+(B_j) + I_c^-]$ \\
$\eta_{\rm av},\ \eta_{\rm mem}$ & $\tfrac12(\eta[B_1] \pm \eta[B_2])$ \\
$B_1$/$B_2$ & written by increasing-/decreasing-phase sweep \\
\hline
\end{tabular}
\end{table}

\emph{Phase-constrained readout.}~The branch-extremum diode contrast requires phase-biasing the junction inside the coexistence window. Embedding the junction in a superconducting loop of screening parameter $\beta_L$ threaded by external flux $\varphi_{\rm ext}$ adds a flux-constraint restoring term to the phase equation,
\begin{equation}
\beta_c\ddot\varphi + \dot\varphi + \frac{\varphi - \varphi_{\rm ext}}{\beta_L} = i_b - \varsigma\cdot i_J(\varphi, h).
\end{equation}
The $h$ relaxation equation is unchanged, with the same sign $\varsigma=-1$ as in section~\ref{sec:dynamics}. This single-junction loop equation does not by itself give a switching threshold at $|i_b|=|i_J|$. As $\beta_L\to0$, the inductive branch absorbs the bias--current mismatch, so a static solution $\varphi\simeq\varphi_{\rm ext}$ exists at any finite $i_b$. A fixed $\varphi_{\rm ext}$ samples only the local value $i_J(\varphi_{\rm ext},h^*)$, not the occupied branch's global CPR extremum.

Consequently, $I_c^+(B_1)$ and $I_c^+(B_2)$ are not switching currents of this single-junction loop. They are branch-resolved maximal supercurrents accessible through CPR spectroscopy: an asymmetric SQUID with a large reference junction maps $i_J(\varphi_{\rm ext})$ point by point, and the extremum appears in the flux modulation.

For the readout simulation we use the full two-junction circuit, with reference current $i_{cr}\sin\varphi_2$, loop inductance, and fluxoid constraint $j\equiv I_{\rm circ}/I_0=(\varphi_2-\varphi_1+\varphi_{\rm ext})/\beta_L$. The branch currents obey $i_{\rm QD}=i_b/2+j$ and $i_{\rm ref}=i_b/2-j$. At $i_b=0$, $\varphi_1\simeq\varphi_{\rm ext}+\arcsin(i_J/i_{cr})+\beta_Li_J$, with the reference-junction term dominating the drag for our parameters. On the stable reference-junction branch, $|i_J|<i_{cr}$, the corresponding effective screening coefficient is $\beta_L^{\rm eff}\equiv\beta_L+(i_{cr}^2-i_J^2)^{-1/2}$. Both preparations receive the same waveforms; the readout is plotted against the common external flux $\varphi_{\rm ext}$ (figure~\ref{fig:squid}), with the recorded device phase $\varphi_1$ tracking the drive as above.

\emph{Common-waveform SQUID flux readout.}~With $i_{cr}=10$ and $\beta_L=0.05$, the reference $3$--$1$--$3$ simulation uses the restricted round trip $0.830\pi\leftrightarrow0.855\pi$ at $i_b=0$. It returns a nearly flat $|\Delta j|=0.328$ (range $0.3268$--$0.3286$), and the return trace retraces the outgoing trace within the plotted resolution. The auxiliary $2$--$1$--$2$ table gives $0.318$. A longer triangle reaching $0.805\pi$ lies outside the validated branch-preserving interval: it crosses the $3$--$1$--$3$ shallow-branch fold and destroys $B_2$. At $T=0.005\Delta$, the auxiliary table still gives approximately $0.317$ on the restricted upper interval; this temperature check is not part of the converged cusp calculation.

\emph{Feedback-off control.}~In an auxiliary $2$--$1$--$2$ circuit scan, $\alpha=0$ gives $\Delta j=0$ for every tested $\beta_L$ from $0.3$ to $0.002$ with the stiff reference, whereas feedback on gives $0.318$ on the same table; the reference $3$--$1$--$3$ result is $0.328$. In the same auxiliary scan, a soft reference with $i_{cr}=2$ and $\beta_L=0.3$ can show ordinary inductive hysteresis near the steep open-loop crossing when $\beta_L^{\rm eff}|\partial_\varphi i_J|\gtrsim1$. The feedback-off control, rather than small $\beta_L$ alone, distinguishes the two effects.

\emph{No switching-current contrast.}~In the auxiliary $2$--$1$--$2$ loop-current simulation, a ramp at rate $2\times10^{-4}$ leaves the written states distinct to $i_b\approx0.51$, but they merge before switching. Fixed-bias dwell brackets the DC switching current at $i_b\in(1.76,1.80]$ identically for both prepared branches in the soft-reference configuration; with the stiff reference, both switch together near $i_b\approx10$. Thus the branch information is read out in the flux channel rather than through a loop switching-current asymmetry.

\emph{CPR spectroscopy.}~The three CPR extrema entering $\eta_{\rm mem}$ can in principle be reconstructed through repeated phase-controlled preparations. The interior $B_1$ minimum and the common maximum are accessible without crossing a fold, whereas the $B_2$ fold-edge extremum is necessarily a destructive single-shot measurement. An auxiliary $2$--$1$--$2$ circuit simulation demonstrates this protocol and reproduces its own static $\eta_{\rm mem}$ to $0.01$ percentage point; the reference $3$--$1$--$3$ extrema are the continuously refined values quoted in section~\ref{sec:diode}.

\section{Branch-resolved spectra and entropy}
\label{app:spectra}

\begin{figure}[!htbp]
\centering
\begin{minipage}[c]{0.59\linewidth}
\includegraphics[width=\linewidth]{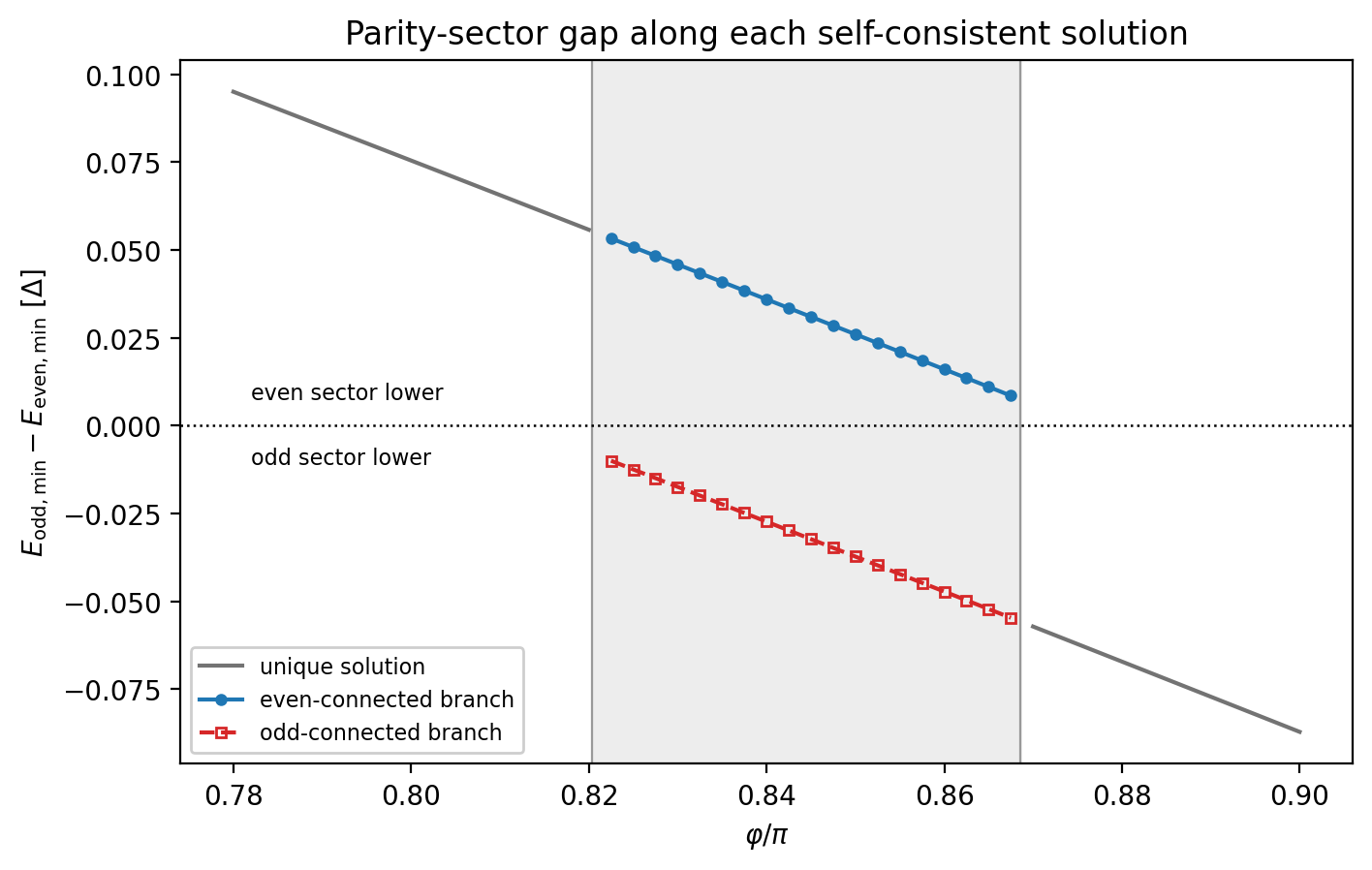}
\end{minipage}\hfill
\begin{minipage}[c]{0.38\linewidth}
\captionsetup{justification=raggedright}
\caption{Signed parity-sector gap along each self-consistent solution (reference $3$--$1$--$3$ map). The plotted quantity $E_{\rm odd,min}-E_{\rm even,min}$ compares the two parity sectors of the same biased Hamiltonian at that branch's own $h^*$. Its sign identifies which sector is lower and its approach to zero diagnoses proximity to the protected crossing. Absolute energies of solutions with different $h^*$ are not compared, and the curves are not a closed-loop thermodynamic potential.}
\label{fig:spectra}
\end{minipage}
\end{figure}

\begin{figure}[!htbp]
\centering
\includegraphics[width=0.85\linewidth]{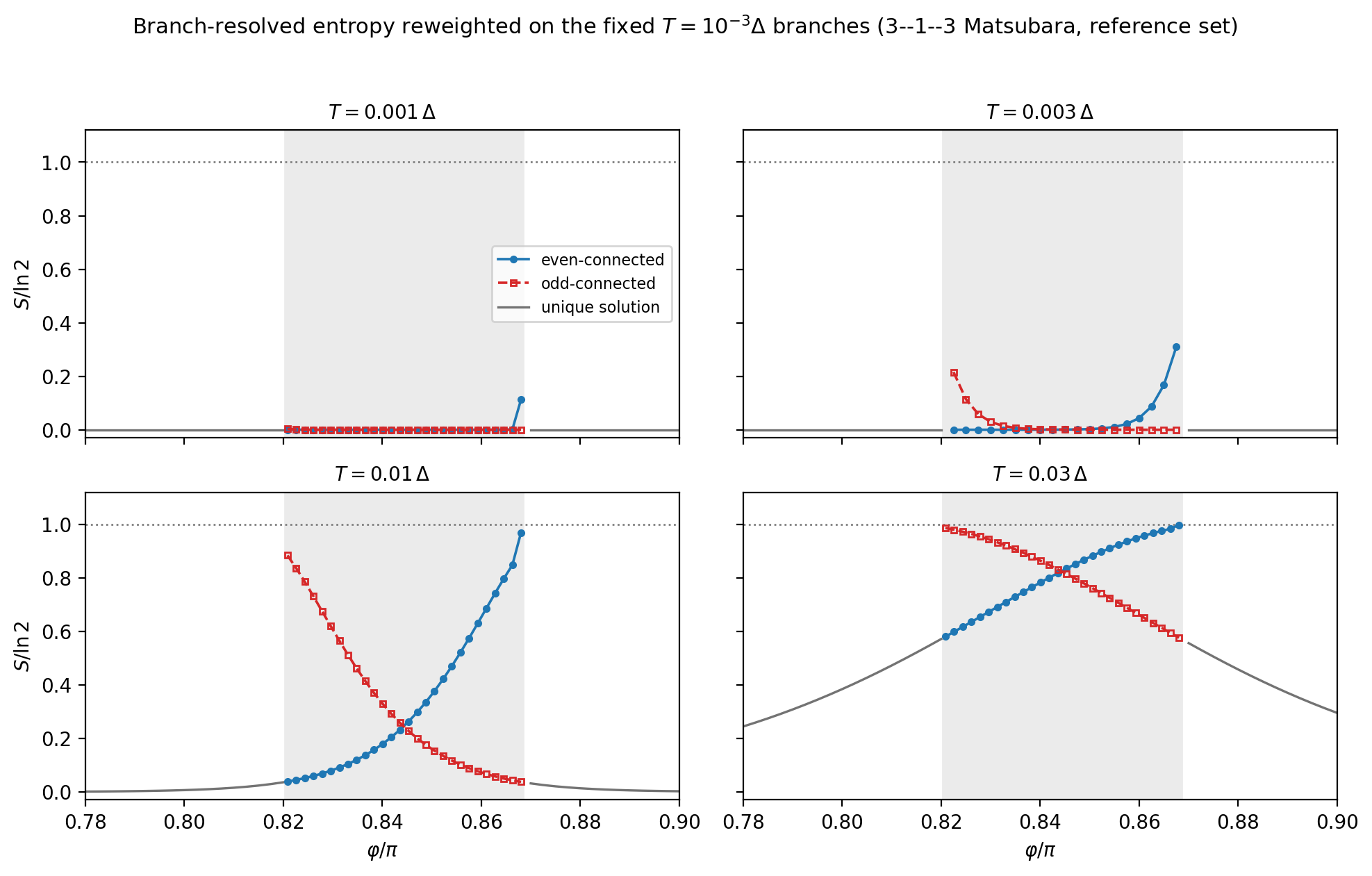}
\caption{Branch-resolved entropy $S/\ln 2$ across and beyond the coexistence window (reference set, $3$--$1$--$3$ Matsubara bath), with Boltzmann weights re-evaluated on the fixed $T=10^{-3}\Delta$ branches. In-window data: the dense scan of figure~\ref{fig:threefold}; out-of-window data: extended branch continuations with the same solver (gray). At low temperature $S\approx0$ outside the window; the $T=3\times10^{-2}\Delta$ panel, which lies above the separately computed $3$--$1$--$3$ collinear cusp endpoint of section~\ref{sec:regime}, shows the expected thermal tails (outside gap $\sim0.06\Delta\sim2T$). The fold-edge peaks appear only for $T\gtrsim|\Delta E_{\rm SD}|$ and sharpen while losing height as $T$ decreases, identifying two-state thermal mixing rather than an exact degeneracy.}
\label{fig:entropyT}
\end{figure}

\begin{figure}[!htbp]
\centering
\includegraphics[width=0.66\linewidth]{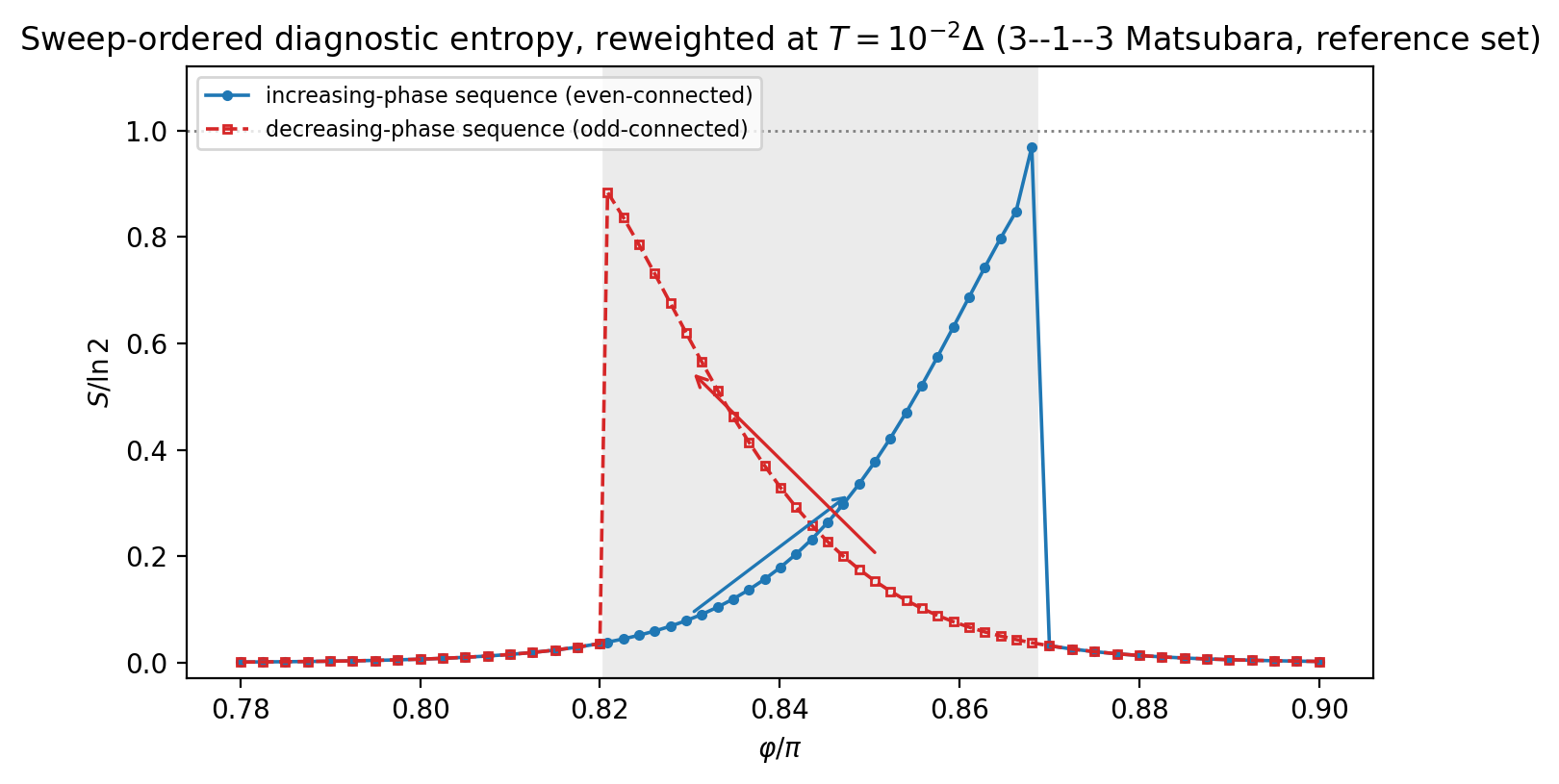}
\caption{Sweep-ordered reconstruction of the diagnostic entropy of figure~\ref{fig:entropyT} along the sweep sequence, reweighted at $T=10^{-2}\Delta$; it is not a dynamical or same-temperature self-consistent sweep. The enhancement toward $\ln 2$ appears at opposite fold phases for the two sweep directions. The two sequences cross near mid-window, while their entropy contrast grows toward and is largest near the opposite fold edges (median $\approx0.45\ln 2$ across the window).}
\label{fig:entropysweep}
\end{figure}

Figure~\ref{fig:spectra} gives the same-Hamiltonian parity-sector gaps, while figures~\ref{fig:entropyT} and~\ref{fig:entropysweep} collect the explicitly reweighted entropy diagnostics.

\renewcommand{\bottomfraction}{0.6}
\renewcommand{\topfraction}{0.95}
\renewcommand{\floatpagefraction}{0.8}

\emph{Parity-sector gaps.}~At each self-consistent root, the biased Hamiltonian $H(\varphi,h^*)$ is resolved into even and odd sectors. Figure~\ref{fig:spectra} plots $E_{\rm odd,min}-E_{\rm even,min}$ for each solution separately: the even-connected branch has the even sector lower, the odd-connected branch has the odd sector lower, and the gap narrows toward the relevant fold. This same-Hamiltonian sector difference is well defined and provides the parity-connection diagnostic used in the main text.
Because the two branches generally have different actuator biases $h^*$, their absolute electronic energies are not used to rank branch occupation or stability. Branch selection is set by the specified controller dynamics, while the dot spin expectation enters the local loop-gain analysis.

\emph{Entropy across and beyond the window.}~Figure~\ref{fig:entropyT} extends the branch-resolved entropy of figure~\ref{fig:threefold}(c) \mbox{beyond the coexistence window} and across temperature, with Boltzmann weights re-evaluated on the fixed $T=10^{-3}\Delta$ branches---a spectral reweighting, not a same-temperature self-consistent branch evolution. Outside the window the unique solution is far from its parity crossing (residual gap $\sim0.06\Delta$), so $S\approx0$ at low temperature; thermal tails appear once $T$ becomes comparable to that gap, as visible at $T=3\times10^{-2}\Delta$. That panel lies above the separately computed $3$--$1$--$3$ collinear cusp endpoint of section~\ref{sec:regime} and, like all panels, is a reweighting of the fixed low-temperature branches. The fold-edge peaks appear only once $T$ reaches the residual gap $|\Delta E_{\rm SD}|$ of the terminating branch, and they sharpen while losing height as $T$ is lowered---the signature of two-state thermal (Schottky-type) mixing rather than an exact degeneracy. In-window data are from the same dense scan as figure~\ref{fig:threefold}; out-of-window data use the same solver on the extended branch continuations. Points immediately at the fold edges inherit branch-continuation interpolation uncertainty, and interpolated points straddling the fold discontinuities are excluded.

\begin{samepage}
Figure~\ref{fig:entropysweep} shows a sweep-ordered reconstruction of the same diagnostic along the sweep sequence: it is not a dynamical or same-temperature self-consistent sweep, but it makes explicit where the enhancement toward $\ln 2$ would appear along each sweep direction---at the two opposite fold phases. The two reconstructions cross near mid-window, while their entropy contrast grows toward and is largest near the opposite fold edges (median contrast $\approx0.45\ln 2$ across the window): accordingly, this reweighted entropy diagnostic is least discriminating near mid-window and becomes increasingly branch-sensitive toward either fold within the coexistence window.
\par\end{samepage}

\end{document}